\documentclass[10pt,journal,compsoc]{IEEEtran}
\usepackage{makecell,booktabs}
\usepackage{amsmath,amssymb,amsfonts}
\usepackage{algorithm,algorithmicx,algpseudocode}
\usepackage{array}
\usepackage{textcomp}
\usepackage{stfloats}
\usepackage{url}
\usepackage{verbatim}
\usepackage{graphicx,subfigure}
\usepackage{cite}
\usepackage{balance}
\usepackage{textcomp}
\usepackage{xcolor}
\usepackage{tabularx}
\usepackage[hidelinks]{hyperref}
\begin{document}

\title{\LARGE Mobility-Aware Dependent Task Offloading in Edge Computing: A Digital Twin-Assisted Reinforcement Learning Approach}

\author{%
\href{https://orcid.org/0000-0003-4366-6243}{Xiangchun~Chen},
\href{https://orcid.org/0000-0002-2725-2529}{Jiannong~Cao},~\IEEEmembership{Fellow,~IEEE,}
\href{https://orcid.org/0000-0003-4875-6950}{Yuvraj~Sahni},~\IEEEmembership{Member,~IEEE,}
\href{https://orcid.org/0000-0002-1653-108X}{Mingjin~Zhang},
\href{https://orcid.org/0000-0002-4851-1278}{Zhixuan~Liang},~\IEEEmembership{Member,~IEEE,}
and~\href{https://orcid.org/0000-0002-8732-3675}{Lei~Yang},~\IEEEmembership{Member,~IEEE}%
\IEEEcompsocitemizethanks{%
\IEEEcompsocthanksitem Xiangchun Chen, Jiannong Cao, Mingjin Zhang, and Zhixuan Liang are with the Department of Computing, The Hong Kong Polytechnic University, Hung Hom, Hong Kong, SAR, China (e-mail: xiang-chun.chen@connect.polyu.hk, csjcao@comp.polyu.edu.hk, mingjin.zhang@connect.polyu.hk, zhixuan.liang@connect.polyu.hk).
\IEEEcompsocthanksitem Yuvraj Sahni is with the Department of Building Environment and Energy Engineering, Hong Kong Polytechnic University, Hung Hom, Hong Kong, SAR, China (e-mail: yuvraj-comp.sahni@polyu.edu.hk).
\IEEEcompsocthanksitem Lei Yang is with the School of Software Engineering, South China University of Technology, Guangzhou 510640, China (e-mail: sely@scut.edu.cn).
\\ Corresponding author: Mingjin Zhang.}}

\markboth{}{}

\IEEEtitleabstractindextext{%
\begin{abstract}
Collaborative edge computing (CEC) has emerged as a promising paradigm, enabling edge nodes to collaborate and execute tasks from end devices. Task offloading is a fundamental problem in CEC that decides when and where tasks are executed upon the arrival of tasks. However, the mobility of users often results in unstable connections, leading to network failures and resource underutilization. Existing works have not adequately addressed joint mobility-aware dependent task offloading and network flow scheduling, resulting in network congestion and suboptimal performance. To address this, we formulate an online joint mobility-aware dependent task offloading and bandwidth allocation problem, to improve the quality of service by reducing task completion time and energy consumption. We introduce a Mobility-aware Digital Twin-assisted Deep Reinforcement Learning (MDT-DRL) algorithm. Our digital twin model equips the reinforcement learning process by providing future states of mobile users, enabling efficient offloading plans for adapting to the mobile CEC system. Experimental results on real-world and synthetic datasets show that MDT-DRL surpasses state-of-the-art baselines on average task completion time and energy consumption.
\end{abstract}

}

% The publisher's notice is placed in the first-page footer of the author manuscript.
\AddToHookNext{shipout/foreground}{%
  \put(48,-762){%
    \parbox[t]{\textwidth}{%
      \raggedright\normalfont\fontsize{7}{8.3}\selectfont
      \textcopyright~2024 IEEE. Personal use of this material is permitted.
      Permission from IEEE must be obtained for all other uses, in any current or future media, including reprinting/republishing this material for advertising or promotional purposes, creating new collective works, for resale or redistribution to servers or lists, or reuse of any copyrighted component of this work in other works.\par
      Published in \textit{IEEE Transactions on Mobile Computing}, vol.~24, no.~4, pp.~2979--2994, April 2025. DOI: \href{https://doi.org/10.1109/TMC.2024.3506221}{10.1109/TMC.2024.3506221}.%
    }%
  }%
}

\maketitle

\IEEEdisplaynontitleabstractindextext
\IEEEpeerreviewmaketitle
\IEEEraisesectionheading{\section{Introduction}\label{sec:introduction}}

The rapid development of the Internet of Things (IoT) has led to a substantial increase in the number of IoT devices. By 2025, there is projected to be 42 billion IoT-connected devices globally, which generate numerous data every day and enable various intelligent applications based on IoT, ranging from smart homes and healthcare monitoring to industrial automation and smart cities \cite{khan2020edge, xu2022full}. Traditionally, these IoT applications are supported by cloud computing, with data collected from IoT devices. The centralization of computational resources in the cloud allows for powerful data processing and storage capabilities. However, cloud computing is not always suitable for handling latency-sensitive and data-intensive applications due to the inherent delay in data transmission.

To address this limitation, edge computing has emerged as a promising solution. Edge computing enables IoT devices to offload computational tasks to edge nodes, which are closer to the data source. This proximity reduces latency and improves the responsiveness of IoT applications, making it an ideal approach for real-time data processing and analysis. Nevertheless, most of previous works offload the computational tasks of IoT devices to a single edge node, which results in resource contention and potential overload of the edge node. This is particularly problematic as the number of IoT devices continues to grow, leading to an increased demand for edge resources. 

Collaborative edge computing (CEC) has been proposed recently to mitigate these challenges. CEC involves the distribution of computational tasks across multiple edge nodes, leveraging their collective resources to enhance performance and reliability. CEC not only alleviates the burden on individual edge nodes but also optimizes the utilization of available computational resources, ensuring more efficient and effective processing of IoT data. However, task offloading in CEC also presents several challenges. The first challenge is network flow congestion. When multiple IoT devices offload tasks to edge nodes simultaneously, the limited bandwidth of edge nodes can lead to network flow congestion, adversely affecting response times. Second, IoT devices are often mobile, and their movement can significantly impact offloading decisions and service performance.

These challenges have not been adequately addressed in existing research. Many studies have focused solely on task offloading without considering network flow scheduling \cite{tran2018joint , gholami2021collaborative , dai2021asynchronous }. Although some work has accounted for flow scheduling, it often overlooks the mobility of IoT devices \cite{huang2019deep,zhan2020deep,zou2020a3c}. Conversely, other studies specifically address device mobility but neglect the aspect of flow scheduling \cite{chen2020multilevel,liu2023energy}. Additionally, some mobility-aware task offloading approaches that use digital twin  \cite{liu2021digital, zhao2023adaptive} often ignore task dependency, which can negatively impact the system efficiency in handling complex tasks.

In this paper, we integrate both network flow scheduling and device mobility to develop a comprehensive solution for task offloading in CEC environments. We propose a digital twin-assisted joint mobility-aware dependent task offloading and network flow scheduling approach to reduce the task completion time and energy consumption. More specifically, to address the mobility issue, we use digital twin techniques to simulate and predict dynamics in workload, edge node distribution, and network conditions in real-time. Based on the sensing and prediction of the network and task status, we propose a Mobility-aware Digital Twin-assisted Deep Reinforcement Learning approach, called MDT-DRL, to make complex decisions, such as offloading decisions, bandwidth allocation, and waiting time in task offloading. We conducted experiments on real-world and synthetic datasets. Experimental results show that MDT-DRL outperforms state-of-the-art baselines on average task completion time and energy consumption.

The novelty of this work lies in leveraging digital twin techniques to address user mobility and dynamic resource availability issues in online joint mobility-aware dependent task offloading and network flow scheduling in CEC. Digital twin captures system dynamics and provides future insights by integrating data analytics and machine learning methods \cite{khan2022digital}, holding the potential for addressing dynamic resource availability issues. Despite its proven efficiency in industrial maintenance \cite{mi2021prediction}, aeronautics and astronautics \cite{tao2018digital}, and task offloading in edge computing \cite{liu2021digital},  the application of digital twin in task offloading and resource allocation remains underexplored. This method enables us to make more informed decisions regarding user mobility and dynamic resource availability, ultimately leading to more efficient task offloading and execution. To summarize, the primary contributions of this paper are as follows: 

\begin{itemize}
    \item We explore the dynamics of user mobility and resource availability in joint mobility-aware dependent task offloading and bandwidth allocation in CEC. We investigate a novel optimization problem for efficient joint mobility-aware dependent task offloading and bandwidth allocation, which is NP-hard.
    
    \item We build an optimization framework that leverages digital twin for efficient task offloading and bandwidth allocation in CEC. We aim to improve the Quality of Service (QoS) by reducing the task completion time and energy consumption of tasks.
    
    \item We develop MDT-DRL, a Mobility-aware Digital Twin-assisted Deep Reinforcement Learning algorithm, to address complexities of user mobility and dynamic resource availability. MDT-DRL incorporates a novel state transition model that leverages digital twin to simulate the state of the CEC environment, facilitating more informed offloading decisions, bandwidth allocation, and waiting time.
    
    \item We evaluate MDT-DRL and baselines on both the real-world testbed and simulations, using real-world and synthetic datasets. Experimental results show that MDT-DRL demonstrates its superiority over state-of-the-art baselines on average task completion time and energy consumption.

\end{itemize}

The remainder of the paper is organized as follows: Section \ref{sec:relatedwork} reviews existing literature, Section \ref{sec:problem-definition} details our problem formulation, Section \ref{sec:solution} describes the MDT-DRL algorithm, Section \ref{sec:performance-evaluation} provides an evaluation of the algorithm, and Section \ref{sec:conclusion} outlines our contributions and future work.

\section{Related Work}\label{sec:relatedwork}

\subsection{Task Offloading in Edge Computing}

Task offloading has been widely studied in the context of edge computing. Various solutions, including algorithmic approaches and heuristic approaches, have been proposed for task offloading and bandwidth allocation \cite{guo2022joint, tran2018joint , gholami2021collaborative , dai2021asynchronous }. However, these solutions ignore task dependencies that affect the quality of service of the applications and resource allocation. Moreover, dependent task scheduling has also been studied \cite{topcuoglu2002performance,hung2018wide,sundar2018offloading}. However, these are unsuitable for online scenarios due to the unknown task profile.

Deep reinforcement learning (DRL) has been used to tackle dynamic task offloading problems, with various DQN-based approaches and policy gradient DRL methods \cite{huang2019deep,zhan2020deep,tang2020deep,wang2020fast,zou2020a3c,wang2021dependent,wang2021computation}. Specifically, Huang et al. \cite{huang2019deep} proposed a Deep-Q Network (DQN) based task offloading algorithm in Mobile Edge Computing (MEC). Tang et al. \cite{tang2020deep} incorporated the LSTM, dueling DQN, and double DQN to solve the task offloading problem in MEC. However, DQN is not suitable for handling problems with high-dimensional action spaces. To address joint optimization problems with high-dimensional action spaces, Wang et al. \cite{wang2021computation} proposed a computation offloading algorithm based on deep deterministic policy gradient (DDPG) to minimize the maximum processing delay in MEC. However, these approaches do not jointly consider network flow scheduling, which can lead to network congestion and suboptimal completion time.

\subsection{Mobility-aware Task Offloading}

Recent research has emphasized the mobility challenges associated with the task offloading problem \cite{liu2023energy, liu2021digital, zhang2020online, ho2020joint, bozorgchenani2021computation, zhang2021ultra, zhao2023meson}. Specifically, Liu et al. \cite{liu2023energy} integrate multiple unmanned aerial vehicles (UAVs) with a multi-agent DRL approach to address real-time mobility. Bozorgchenani et al. \cite{bozorgchenani2021computation} focused on reducing task latency in vehicular settings by predicting offloading performance. However, these approaches do not fully mitigate the impact of network congestion. To enhance network performance, Liu et al. \cite{liu2021digital} proposed a digital-twin-assisted task offloading scheme based on double deep-Q-learning for cooperative mobile-edge servers (MES), which utilized channel state information and blockchain for MES selection. Zhang et al. \cite{zhao2023meson} proposed a mobility-aware dependent task offloading scheme for urban vehicular edge computing using a DRL algorithm. However, these studies generally overlook the impact of task dependency or network flow scheduling, which significantly affects performance.

\subsection{Digital Twin in Edge Computing}

Existing studies have addressed the application of digital twin in edge computing. Wang et al. \cite{wang2019delay} and Chen et al. \cite{chen2020iot} utilized DRL to manage dynamic edge environments, but their reliance on prior information and human instruction is a limitation. DT-assisted methods have also been proposed \cite{dai2020deep,liu2021digital}. Dai et al. \cite{dai2020deep} used an asynchronous actor-critic algorithm for stochastic computation offloading and resource allocation. Liu et al. \cite{liu2021digital} employed a combination of the decision tree algorithm and double deep-Q-learning for task offloading to cooperative mobile-edge servers. Some studies have addressed the task offloading  using  digital twin technology. Chen et al. \cite{chen2020multilevel} developed a UAV-assisted MEC system using long short-term memory and DRL for offline training of a digital twin. Their approach, however, neglects real-time network dynamics and congestion. Integrating digital twin technology with a generative adversarial network, Zhao et al. \cite{zhao2023adaptive} proposed an Adaptive Swarm Intelligent Offloading Scheme for task offloading decision-making, enhancing the reliability of computing services for vehicles. However, this method may face challenges in adapting to dynamic vehicular environments due to its reliance on static training, potentially compromising its effectiveness in real-world scenarios.

In conclusion, existing studies on task offloading often overlook network flow scheduling, leading to network congestion and suboptimal task completion time. Additionally, mobility-aware approaches fail to adequately consider network flow scheduling or task dependencies, which negatively impacts system efficiency. To address these limitations, the novelty of our work is developing a comprehensive task offloading framework that considers device mobility, network flow scheduling, and task dependencies. Our novel digital twin-assisted reinforcement learning algorithm aims to reduce energy consumption and latency, providing an efficient solution for complex task offloading.

\section{System Model and Problem Formulation}\label{sec:problem-definition}

\begin{figure}[t]
    \centering
    \includegraphics[width=0.7\linewidth]{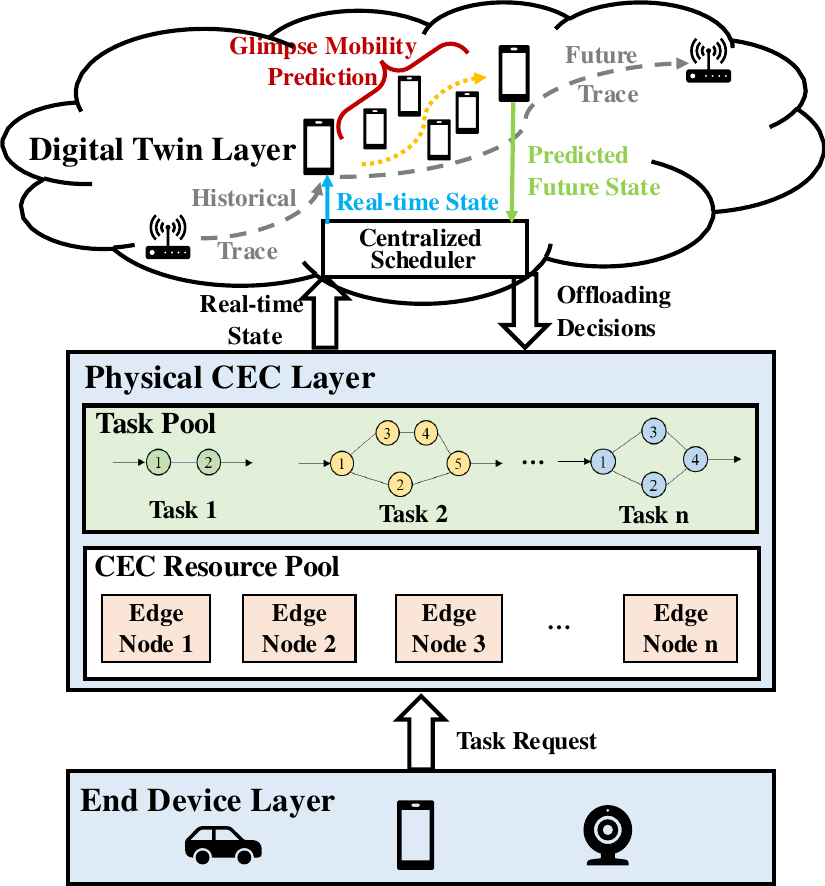}
    \caption{The digital twin-based mobility-aware dependent task offloading framework, consisting of the end device, physical CEC, and digital twin layer.}
    \label{fig_cec}
\end{figure}

\subsection{System Model} 

Fig.~\ref{fig_cec} illustrates the three-layer framework of our digital twin-based mobility-aware dependent task offloading, which consists of the end device layer, the physical CEC layer, and the digital twin layer.

\begin{itemize}
    \item In the end device layer,  end devices (e.g., vehicles, smartphones, cameras) are responsible for initiating application tasks. These task requests are then sent to edge nodes for processing.
    \item The physical CEC layer consists of two sub-layers: a task pool and a CEC resource pool. The task pool organizes tasks in a Directed Acyclic Graph (DAG) flow, showing their interdependencies. The CEC resource pool comprises a network of interconnected edge nodes that collaborate to execute tasks by sharing computational resources and data.
    
    \item The digital twin layer operates as a predictive and decision-making cloud. The digital twin model uses real-time state, historical traces of operations, and predictive modeling techniques (represented as 'glimpse mobility prediction') to foresee future computing demands and mobility patterns of mobile users. The centralized scheduler integrates these predictions to optimize task offloading and bandwidth allocation decisions for upcoming tasks.
    
\end{itemize}

The framework operates on divided time slots, splitting the timeline into $K$ frames (e.g., seconds), where each frame comprises subintervals (e.g., milliseconds) labeled $T$, with $T \geq 1$.  Let the time slot sequence be $\{0, T, \ldots, K \cdot T\}$, the frame $[t, t + T]$ has $t = k \cdot T$ for $k = 0, 1, \ldots, K$, which indicates the start of the frame at the $k$-th slot. 

\begin{figure}[t]
    \centering
    \includegraphics[width=\linewidth]{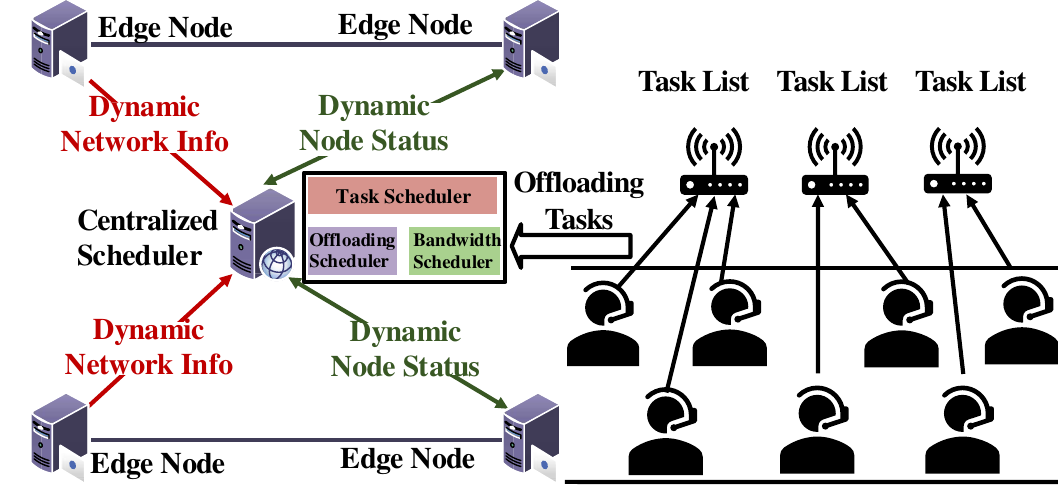}
    \caption{Mobility-aware task offloading in collaborative edge computing.}
    \label{fig_mobile_cec}
\end{figure}

Fig.~\ref{fig_mobile_cec} shows the architecture of the online mobility-aware task offloading collaborative edge computing system. It comprises multiple edge nodes and a central scheduler, which coordinates task distribution and system management. Each edge node communicates dynamic network information and node status to the centralized scheduler in the digital twin layer. The centralized scheduler plays a crucial role in decision-making. With the centralized scheduler, a task scheduler allocates tasks based on current network conditions and computing resources. Edge access points are connected to edge nodes and display a task list, which manages tasks offloaded from mobile users.

\subsection{Task Model}

There are $M$ tasks consisting of interdependent subtasks. These are modeled as DAGs, represented by $CT = \{CT_i \mid 1 \leq i \leq M\}$. Here, each task $i$ is expressed as $CT_i = (T_i, P_i)$, where $T_i$ is the set of subtasks and $P_i$ is their interdependencies. Specifically, $T_i = \{j \mid 1 \leq j \leq N_i\}$, where $N_i$ is the number of subtasks in task $i$. Each subtask is linked to preceding subtasks through specific dependencies. Task dependency is the degree to which the data and execution of different subtasks within a composite task rely on one another's outputs or processing states \cite{chen2024dynamic}. It reflects the interconnectedness and the reliance of subtasks on the sequential or parallel flow of information \cite{sahni2020multihop}. Tasks differ in their demands for computation and communication resources. The input data amount of subtask $j$ in task $i$ is $D_{i,j}$, while the computational load is $C_{i,j}$. The predecessor set for subtask $j$ is denoted as $Pd_{i,j}$. Many modern applications are modeled in such a way. Those applications are complex in nature, structured on a microservices architecture style, consisting of a large number of interdependent and loosely coupled modules/subtasks.

\begin{figure}[t]
    \centering
    \includegraphics[width=0.7\linewidth]{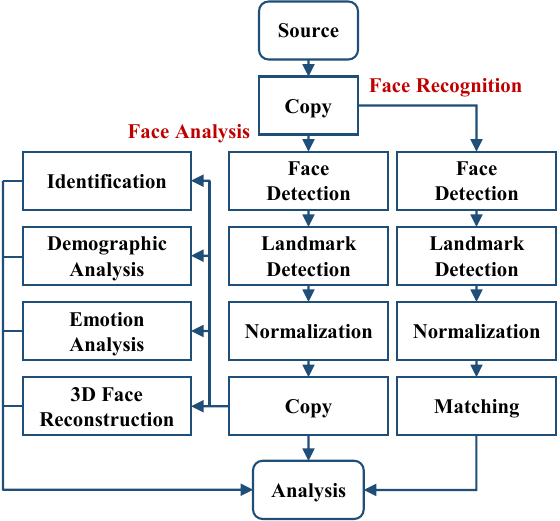}
    \caption{A task graph example of the real-world face tracking application.}
    \label{fig:example}
\end{figure}

\textbf{A Task Graph Example of Real-world Application:} Fig.~\ref{fig:example} shows a task graph example of a real-world face tracking application. The application is modeled as a DAG, illustrating the complex relationships and dependencies between various face analysis tasks. The graph consists of two main branches: face recognition and face analysis. The face recognition branch then proceeds to matching and identification, while the face analysis branch splits into multiple parallel tasks. This representation demonstrates how real-world applications can be profiled into task graphs. The arrows indicate the flow of data and processing order, highlighting the sequential and parallel nature of task execution.

\subsection{Network Model}

The network model is represented by a connected graph $G = (V, E)$, where $V = \{v \mid 1 \leq v \leq \alpha\}$ is the set of edge nodes and $\alpha$ is the total number of edge nodes. The link set $E$ connects these nodes and is defined by $E = \{e_{j,k} \mid j, k \in V\}$. The resource consumption of an edge node $n$ is defined by $\langle R_{i,j}, AR_{n,t} \rangle$, where $R_{i,j}$ indicates the resource needed to complete subtask $j$ in task $i$, and $AR_{n,t}$ represents the available resources at edge node $n$ at time $t$. 

\subsection{Mobility Model}

The mobility model captures the dynamics of end devices and edge nodes, including their location, speed, and acceleration. This model directly impacts the system's ability to efficiently manage and allocate resources in a dynamic, mobile environment.  Specifically, we focus on a main type of mobility model known as the random waypoint model \cite{bai2004survey}. We opt for this model over others due to its ability to realistically simulate random, independent movements of mobile users, including mobile phones, vehicles, and cameras, which represents the mobility patterns in edge computing. Unlike other models that might assume more predictable paths, such as the Manhattan grid model, the random waypoint model offers flexibility by allowing random selections of destinations and speeds. 

Mobility introduces several challenges, which affect the efficiency of communication and computation. The first challenge revolves around resource allocation. The uncertain movements of users require sophisticated predictive algorithms and flexible resource management strategies to adapt to continually changing network topologies. The second challenge addresses network performance, which depends on network density and topology changing constantly in a mobile environment. Table~\ref{table1} presents the main notations used in the paper.

\subsection{Digital twin-assisted Collaborative Scheduling}

In the CEC network, we first consider a snapshot of arriving tasks. Let the CEC network $G = (V, E)$. The digital twin model is performed in the distant cloud to guarantee the accurate prediction of tasks and edge nodes in real-time.  The centralized scheduler is to minimize the task completion time and energy consumption in the time snapshot, considering the available  resource in the CEC resource pool. Specifically, we will decide which edge node to allocate a task to, when to execute a task, and the bandwidth allocated to intermediate data flow among tasks. With a digital twin, we can dynamically predict the trajectory and resource availability of each edge node.

The completion time of a task consists of four parts: the task upload time, the task computation time, the flow transmission time, and the download time of task results.

\subsubsection{Computation Time} 

$PS^t_{n,t}$ represents the average processing speed of the assigned edge node $n$ at sampling interval $t$. Let $W_{i,j}$ be the waiting time of subtask $j$ in task $i$. The computation time $PT_{i,j}$ of subtask $j$ of task $i$ is defined as:

\begin{equation}
    PT_{i,j} = \frac{C_{i,j}}{PS^t_{n,t}} + W_{i,j}
\end{equation}

\subsubsection{Flow Transmission Time} 

$B^t_{f,i,j}$ is a continuous decision variable to express the bandwidth allocated to the flow $f$ for the subtask $j$ of the task $i$ at time $t$. $P_f$ is the routing path of flow $f$. We assume this to be the shortest path between the source node and the destination node. $BW^t_{e}$ represent the remaining bandwidth of edge link $e$ at time $t$. The scale of $B^t_{f,i,j}$ is:

\begin{equation}
    0 < B^t_{f,i,j} < \min_{e \in P_f} BW^t_{e}
\end{equation}

\textbf{Propagation Delay and Path Loss.} The physical distance $d$ between the transmitting and receiving edge nodes affects the signal's path loss $PL_d$, which in turn influences the signal-to-noise ratio (SNR) and the data transfer rate. The path loss $PL_d$ can be expressed as:

\begin{equation}
    PL_d = PL_0 + n \times \log_n (d)
\end{equation}

Where $PL_0$ is the path loss at a reference distance, and the coefficient $n$ is typically used to represent the path loss exponent in a logarithmic scale with base $n$.

The SNR at a distance $d$, denoted as $\text{SNR}_d$, is then calculated by taking into account the transmitted power $P_t$ and the noise power $N$. The SNR $\text{SNR}_d$ is expressed as:

\begin{equation}
    \text{SNR}_d = \frac{P_t - PL_d}{N} 
\end{equation}

The maximum achievable data rate $DR^t_{f,i,j}$ of the flow $f$ for subtask $j$ in task $i$ at time $t$ is calculated by the Shannon-Hartley theorem for channel capacity \cite{yu2018dmpo}.

\begin{equation}
    DR^t_{f,i,j} = B^t_{f,i,j} \times \log_2(1 + \text{SNR}_d)
\end{equation}

Incorporating waiting time $\epsilon_{f}$ and propagation delay $PD_{f,i,j}$, the flow transmission time $BT_{f,i,j}$ of flow $f$ for subtask $j$ is calculated as:

\begin{equation}
    BT_{f,i,j}= \frac{D_{i,j}}{DR^t_{f,i,j}} + \epsilon_{f} + PD_{f,i,j}
\end{equation}

To be specific, $UT_{i,j}$ is the upload time of subtask $j$ in task $i$ to an edge node $k$. $DT_{i,j}$ is the downloading time of subtask $j$'s result in task$i$. The finish time $FT_{i,j}$ of subtask $j$ in task $i$ can be calculated as:

\begin{equation}
    FT_{i,j} = UT_{i,j} + PT_{i,j} + BT_{f,i,j} + \max_{k \in Pd_{i,j}} (FT_{k}) + DT_{i,j}
\end{equation}

Where $Pd_{i,j}$ represents the set of predecessors of subtask $j$. The finish time $TT_{i}$ of task $i$ is calculated as:

\begin{equation}
    TT_i = \max_{j \in T_i} FT_{i,j} 
\end{equation}

\subsubsection{Energy Consumption}

Energy consumption is another major factor that influences system performance in the context of the CEC, which includes the computation and transmission energy cost.

\textbf{Computation Energy Consumption:} Energy is consumed by computation processes when executing local tasks on edge nodes. The computation energy $EC^c_{i,j}$ of subtask $j$ in task $i$ is calculated as:

\begin{equation}
    EC^c_{i,j} = P^c_n \cdot PT_{i,j}
\end{equation}

Where $P^c_n$ is the computational power of the edge node $n$ and $c$ is a power coefficient \cite{wang2021dependent}. $PT_{i,j}$ denotes the computation time of subtask $j$ in task $i$.

\textbf{Transmission Energy Consumption:} When tasks are offloaded, the transmission energy consumption $EC^x_{i,j}$ for subtask $j$ in task $i$ is mainly due to data transmission. $P^x_u$ indicates the transmitting power of edge link $u$.

\begin{equation}
    EC^x_{i,j} = P^x_u \cdot BT_{f,i,j}
\end{equation}

The total energy consumption $EC_i$ of task $i$ is:

\begin{equation}
    EC_i = P_{Tx} \cdot UT_i + \sum_{j \in CT_i} (EC^c_{i,j} + EC^x_{i,j}) + P_{Rx} \cdot DT_i
\end{equation}

Where \(P_{Tx}\) and \(P_{Rx}\) denote the transmission and reception power levels, respectively, and \(UT_{i}\) and $DT_i$ are the uplink and downlink transmission times for task \(i\).

The task completion time and energy consumption for an offloading plan of all tasks are calculated as, respectively:

\begin{equation}
    TT = \sum_{1 \leq i \leq \beta} TT_i
\end{equation}

\begin{equation}
    EC = \sum_{1 \leq i \leq \beta} EC_i
\end{equation}

Quality of service (QoS) evaluates the effectiveness of an offloading plan, considering both task completion time and energy consumption. As suggested in \cite{wang2021dependent}, QoS can be expressed as a weighted sum where task completion time $TT$ and energy consumption $EC$ are normalized against their respective maximum values, $TT_{max}$ and $EC_{max}$.

\begin{equation}
    J = -\left(\lambda_t \cdot \frac{TT}{TT_{max}} +  \lambda_e \cdot \frac{EC}{EC_{max}}\right)
\end{equation}

Where $\lambda_t$ and $\lambda_e \in [0, 1]$ are scalar weights for task completion time and energy consumption, respectively. Specifically, we propose a framework for adjusting the weighting factors, $\lambda_t$ and $\lambda_e$, based on specific real-world applications. First, we begin with normalization, where ACT and EC are normalized by dividing each by their maximum observed or possible value within the system. Second, weight assignment involves allocating weights \(\lambda_t\) and \(\lambda_e\) based on the significance of latency and energy consumption in real-world applications, ensuring \(\lambda_t + \lambda_e = 1\). Then, during calculation, these normalized values of ACT and EC are used to compute QoS, quantifying QoS as the weighted average of latency and energy differences. Finally, in the adjustment and testing phase, weights are fine-tuned based on real-world testing and feedback, recognizing that different applications may require different balances between latency and energy consumption.

\textbf{Objective:} The objective is to improve the QoS by reducing the task completion time and energy consumption submitted at time $t$. The objective can be formulated as:

\begin{equation}
    \max J
\end{equation}

This is equivalent to:

\begin{equation}
    \min \lambda_t * \frac{TT}{TT_{max}} +  \lambda_e * \frac{EC}{EC_{max}}
\end{equation}
Subjects to Constraints:

\begin{gather}
    % \sum_{n=1}^{\alpha} \delta_{i,j,n,t} = 1, \quad \forall i, j \label{unique} \vspace{10ex}\\
    \sum_{i=1}^{M} \sum_{j=1}^{N_{i}} R_{i,j} \cdot \delta_{i,j,n,t} \leq AR_{n,t} \label{resource} \vspace{10ex}\\
    \sum_{i=1}^{M} \sum_{j=1}^{N_{i}} B^t_{f,i,j} \leq \min_{e \in P_f} BW^t_{e}, \quad e \in P_{f} \label{bandwidth} \vspace{10ex}\\
    P^c_n \leq P^c_{max,n} \quad \quad {\forall} 1 \leq n \leq \alpha \label{cons8} \vspace{10ex}\\
    P^x_u\leq P^x_{max,u} \quad \forall 1 \leq u \leq p \label{cons9} \vspace{10ex}\\
    0 \leq Dis \leq n^{\frac{P_t - PL_0}{n}} \label{distance}
\end{gather}

Here, $Dis$ is the maximum distance among edge nodes and $\delta_{i,j,n,t}$ specifies a boolean variable denoting whether the subtask $j$ in task $i$ will be assigned to edge node $n$ in time $t$. Eq.~\eqref{resource} and Eq.~\eqref{bandwidth} represent resource availability constraints. Eq.~\eqref{resource} indicates that the resource consumption of all tasks allocated to node $n$ must not exceed the available resources of node $n$ at time $t$. Eq.~\eqref{bandwidth} ensures that the allocated bandwidth of a link $k$ does not exceed its available bandwidth capacity. Eq.~\eqref{cons8}) the computation power $P^c_n$ used by edge node $n$ should not exceed its maximum power budget $ P^c_{max,n}$ in order to avoid the node overloading. Eq.~\eqref{cons9}) the transmission power $P^x_u$ used by edge link $u$ should not exceed its maximum power budget $P^x_{max,u}$ in order to manage the wireless communication overhead. Eq.~\eqref{distance} ensures that each edge node does not exceed the network's coverage range, and hence the data transfer rate of an edge node is more than zero.

\begin{table}[t]
    \caption{Main Notations Used in the Paper}
    \centering
    \label{table1}
    \renewcommand\arraystretch{0.1}
    \begin{tabular}{lp{.78\linewidth}}
        \toprule
        $M$ & Total number of tasks in the system \\
        \midrule
        $CT$ & Set of tasks, where each task is denoted as $CT_i$ \\
        \midrule
        $T_i$ & Set of dependent tasks within $CT_i$ \\
        \midrule
        $P_i$ & Dependencies among tasks within $CT_i$ \\
        \midrule
        $D_{i,j}$ & Size of the input data packet for subtask $j$ of task $i$ \\
        \midrule
        $C_{i,j}$ & Computation load for subtask $j$ of task $i$ \\
        \midrule
        $Pd_{i,j}$ & Set of predecessors for subtask $j$ within task $i$ \\
        \midrule
        $N_i$ & Number of tasks in task $i$ \\
        \midrule
        $\alpha$ & Total number of edge nodes \\
        \midrule
        $G$ & Network model represented as a graph $G = (V, E)$ where $V$ is edge node set and $E$ is edge link set \\
        \midrule
        $AR_{n,t}$ & Amount of available resources at edge node $n$ at time $t$ \\
        \midrule
        $R_{i,j}$ & Amount of resources required by subtask $j$ in task $i$ \\
        \midrule
        $PS^t_{n,t}$ & Average processing speed of edge node $n$ at time $t$ \\
        \midrule
        $PT_{i,j}$ & Computation time for subtask $j$ of task $i$ \\
        \midrule
        $B^t_{f,i,j}$ & Bandwidth of flow $f$ for subtask $j$ in task $i$ at time $t$ \\
        \midrule
        $BW^t_{e}$ & Remaining bandwidth of edge link $e$ at time $t$ \\
        \midrule
        $DR^t_{f,i,j}$ & Maximum data rate of flow $f$ for subtask $j$ in task $i$ at time $t$ \\
        \midrule
        $\epsilon_{f}$ & Waiting time of the flow $f$ to be transmitted \\
        \midrule
        $BT_{f,i,j}$ & Total transmission time of flow $f$ for subtask $j$ \\
        \midrule
        $TT_i$ & Finish time of task $i$ \\
        \midrule
        $W_{i,j}$ & Waiting time of subtask $j$ in task $i$ \\
        \midrule
        $S_t$ & The system state at time \( t \) \\
        \midrule
        $A_t$ & Action taken by the scheduler at time \( t \) \\
        \midrule
        $r_{t}$ & Reward function value at time \( t \), representing the negative weighted sum of task completion time \\
        \bottomrule
    \end{tabular}
\end{table}

\section{Mobility-aware Digital Twin-assisted Deep Reinforcement Learning Algorithm} \label{sec:solution} 

Based on the problem formulation, this section formulates the problem as a Markov Decision Process (MDP), and an offloading strategy using a digital twin-assisted DDPG is proposed to optimize the offloading process.

\subsection{Markov Decision Process}

In the modeled MDP, the scheduler within the CEC system selects an offloading device and assigns bandwidth for incoming tasks, thereby leading to the state transition. The state transition is denoted as $Pr[S_{t+1}=s'| S_t=s, A_t=a]$, with $S_t$ representing the current state, $A_t$ the scheduler's action, and $S_{t+1}$ the next state. The scheduler, acting as an agent, decides the action that results in the most favorable state transition, with the goal of the best cumulative reward in the future, and thus solves the problem of efficient task offloading in an edge network.

\subsection{State Space}

The state space is defined by the combination of the information of end devices $\text{EN1}$, edge nodes $\text{EN2}$, tasks $\text{CT}$, and network $\text{NI}$. At time $t$, the state reflects the scheduling results of prior tasks and current network flows.

\begin{equation}
    S = \{s_t | s_t = (\text{EN}_1, \text{EN}_2, CT, NI_t) \}
\end{equation}

\begin{equation}
\text{EN1} = \{\text{EN1}^t_i |\text{EN1}^t _i = (MS1^t_i, X1^t_i, Y1^t _i)\}
\end{equation}

\begin{equation}
\text{EN2} = \{\text{EN2}^t _i |\text{EN2}^t _i = (MS2^t_i, X2^t _i, Y2^t _i)\}
\end{equation}

\begin{equation}
    CT = \{CT_i | CT_i = (T_i, P_i )\}
\end{equation}

\begin{equation}
    NI_t = \{BW^t_1, ... BW^t_p, AR^t_1, ..., AR^t_\alpha\}
\end{equation}

Here, $\text{EN1}$ denotes the end devices' information of movement speed $MS1^t_i$ and the set of location coordinates $<X1^t_i,Y1^t_i>$. $\text{EN2}$ is the edge node information of movement speed $MS2^t_i$ and set of location coordinates $<X2^t_i,Y2^t_i>$. $CT$ is data related to task DAGs including tasks $CT_i$, a vector $T_i$ of dependent tasks, and their dependencies $P_i$. $NI_t$ is the network environment state vector, with the bandwidth of links and the condition of resources at edge nodes. Here, $p$ refers to the number of edge links and $\alpha$ refers to the number of edge nodes.

\subsection{Action Space} 

The action space includes the offloading decision $q_{i,t}$, allocated bandwidth $\eta_{i,t}$, and the waiting time $\epsilon_{i,t}$ for task flows. Each action induces a state change and corresponding reward, optimizing the offloading strategy in the network.

\begin{equation}
a_{t} = \left\{ a_{i, t} | a_{i, t} = \left\{q_{i,t}, \eta_{i,t}, \epsilon_{i,t} \right\} \right\}
\end{equation}

\subsection{Reward Function}

The reward function gives the immediate benefit derived from the execution of an action. The reward $r_{t}$ is the negative value of the weighted sum where task completion time $TT$ and energy consumption $EC$ are normalized against their respective maximum values, $TT_{max}$ and $EC_{max}$.

\begin{equation}
    r_{t} = - (\lambda_t * \frac{TT}{TT_{max}} +  \lambda_e * \frac{EC}{EC_{max}})
\end{equation}

\subsection{Mobility-aware Digital Twin-assisted Deep Reinforcement Learning}

\subsubsection{Digital Twin Model}

\begin{figure*}[t]
	\centering
        \includegraphics[width=0.6\linewidth]{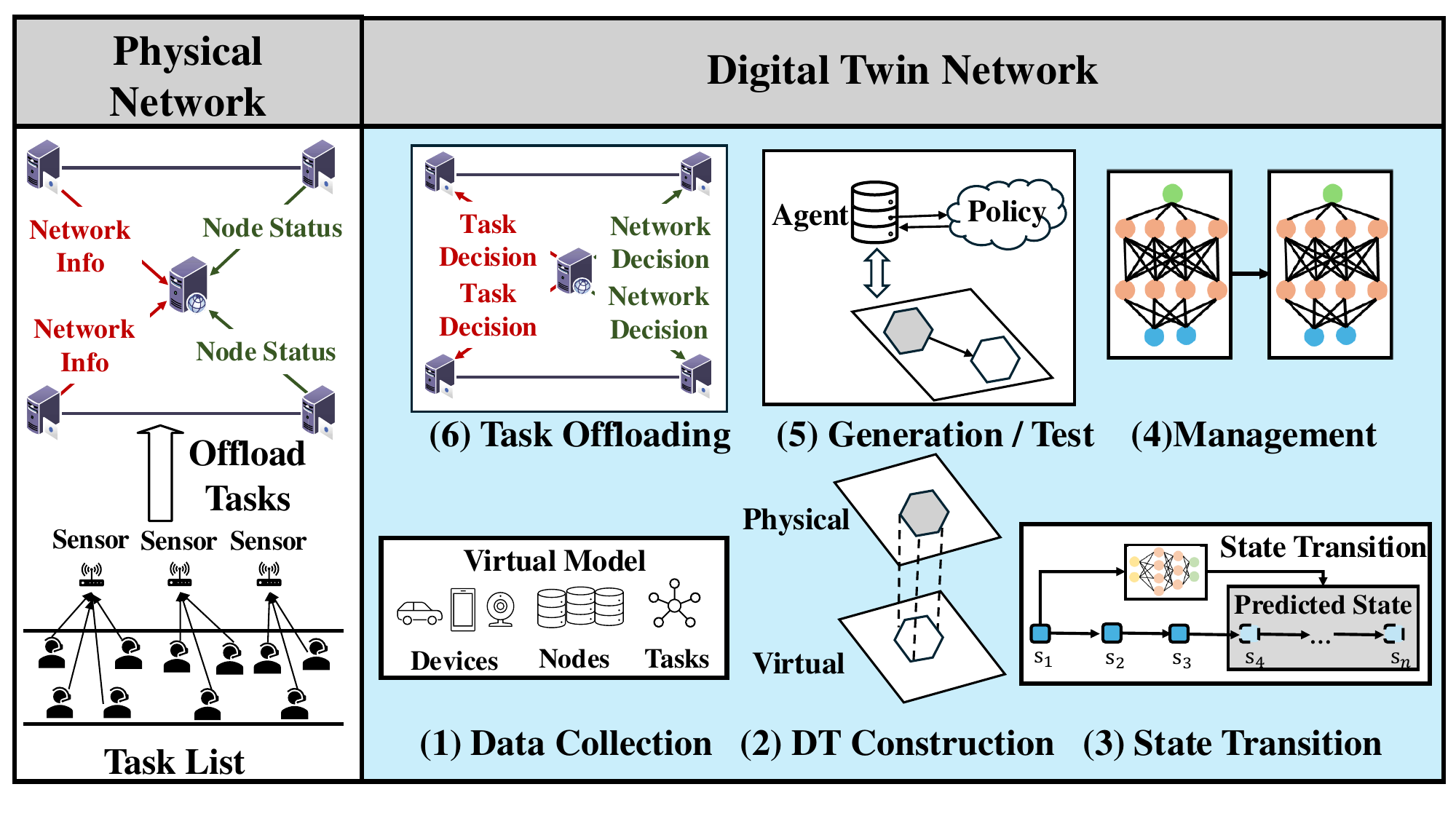}
        \caption{The hierarchical digital twin architecture for task offloading.}
        \label{fig_dt}
\end{figure*}

Inspired by the ELITE \cite{zhao2022elite}, we adopt a hierarchical digital twin architecture for task offloading. It has significant advantages, including (1) enhanced prediction accuracy of rapid environmental dynamics through real-time state synchronization between physical and virtual environments, and (2) reduced latency and energy consumption via optimized resource allocation. In Fig.~\ref{fig_dt}, we present the hierarchical digital twin architecture, including the physical network and digital twin network.

\begin{enumerate}
    \item The physical network uses various sensors that collect real-time data and system state. This data includes task data (e.g., dependencies and attributes), dynamic network information (e.g., bandwidth), and node status(e.g., CPU usage and mobility).
    \item In the digital twin network , the physical system is modeled using mathematical and computational techniques that represent its dynamics, behaviors, and interactions. This can include state machines, differential equations, or other modeling frameworks \cite{alam2017c2ps}. Edge nodes are modeled as a computational entity with distinct resource constraints and mobility patterns. Edge links are modeled as communication channels with bandwidth capacity. Tasks are modeled as DAGs with specific attributes.
    \item Sensors bridge the physical network and the digital twin network, by continuously collecting and synchronizing real-time state and data with the digital twin network. It enables immediate reflection of physical state changes in the virtual environment.
\end{enumerate}

Specifically, in the right of Fig.~\ref{fig_dt}, the Digital Twin implementation follows a systematic workflow:

\begin{enumerate}
    \item \textbf{Data Collection}: Aggregate operational data from physical sensors through virtual model.
    \item \textbf{DT Construction}: Create a high-fidelity virtual replica of the physical network. This digital twin enables detailed simulation and exploration of tasks, links, and node dynamics without impacting the actual network operations.
    \item \textbf{State Transition}: Predict future network states from the current state, which assists in proactive network management and decision-making.
    \item \textbf{Management}: Implement control policies for real-time adjustment of digital twin model parameters based on the physical network's feedback.
    \item \textbf{Generation/Test}: Evaluate potential task offloading decisions in the virtual environment, providing a comprehensive potential impact evaluation without risking physical network stability.
    \item \textbf{Task Offloading}: Deploy validated policies to the physical network, where the centralized scheduler executes optimized task offloading decisions based on the DT-derived insights.
\end{enumerate}

\begin{algorithm}[t]
	\caption{Digital Twin Modeling Algorithm}
	\label{alg_digital}
 	\textbf{Input:} Current state $s$, action $a$, reward $r$, next state $s\_$, real-time mobility data $m$;
        \begin{algorithmic}[1]
            \Require Number of epochs as $ep$, batch size as $bs$, learning rate as $lr$, synchronization frequency $sync_{freq}$.
            \State Initialize the transaction model $t_{model}$, the reward model $r_{model}$, and the state transition model $s_{model}$ with mobility-aware adjustments.
            \State Train the transaction model $t_{model}$, the reward model $r_{model}$, and the state transition model $s_{model}$ using the defined datasets, epochs, batch size, and learning rate.
            \State Update the state transition model $s_{model}$ with mobility-aware data:
            \For {each epoch from 1 to $ep$}
                \State Augment the state data $s$ with real-time mobility data $m$ to reflect current environmental dynamics.
                \State $\hat{s}_{t+1} \leftarrow f_{\phi_s}(s_t, a_t, m_t)$
        
                \State Fit the state transition model $s\_{model}$ using augmented state data $s' = (s, m)$ and action $a$.
                \State Train on the residual loss between the predicted next state and the actual state.
                
                \State Synchronize the physical and digital twin layers at intervals defined by $sync_{freq}$ to keep the models updated with the latest mobility data.
        
                \State Use the updated state transition model to predict future states considering mobility.

                \State $\hat{s}_{t+1} \leftarrow s_t + f_s(s_t, a_t, m_t)$ 
                
                \State Estimate the reward using the predicted state $\hat{s}_{t+1}$ and calculate the reward function.
                
                \State Update the models based on the feedback from the predicted next state and reward analysis.
            \EndFor
        \end{algorithmic}
\end{algorithm}

\textbf{State Transition Model.} Utilizing a deep neural network delineated by $\phi_s$, this model simulates state transitions by mapping each state-action pair to its next state:

\begin{equation} \label{state}
    \forall s_t \in \mathcal{S}, a_t \in \mathcal{A}, \quad \hat{s}_{t+1}=f_{\phi_s}\left(s_t, a_t\right)
\end{equation}

As outlined in Algorithm~\ref{alg_digital}, the state transition model is optimized by supervised learning through regression analysis where the residual between the calculated next state and actual state is computed as mean squared error.

\begin{equation}
    \min _{\phi_s} \frac{1}{|\mathcal{D}|} \sum_{\left\langle s_t, s_{t+1}, a_t, r_t\right\rangle \in \mathcal{D}}\left\|s_{t+1}-\left(s_t+f_s\left(s_t, a_t\right)\right)\right\|^2
\end{equation}

Where $\mathcal{D}$ is the replay buffer and $f_s$ is the functional mapping of state-action pairs to their respective state differentials, $\Delta s = s_{t+1} - s_t$. During the training process in each epoch, we switch between fitting the model and updating the agent based on data obtained through observations.

\textbf{Estimating the reward using the state model.} Based on the model-based reinforcement learning, we predict the next state by the learned state model and use it to estimate the available bandwidth and other resources. Therefore, the reward function is defined as: 

\begin{equation} \label{reward}
    r_t=-\max _{i \in CT} \max _{j \in CT_j}[\frac{C_{i,j}}{P(s_{node}^{t+1})}+W_{i,j}+\frac{D_{i,j}}{s_{link}^{t}}]
\end{equation}

Where $s_{node}^{t+1}$ denotes the predicted next state given by the state transition model.

\subsubsection{Digital Twin-assisted Deep Deterministic Policy Gradient}

\begin{figure*}[t]
    \centering
    \includegraphics[width=0.75\linewidth]{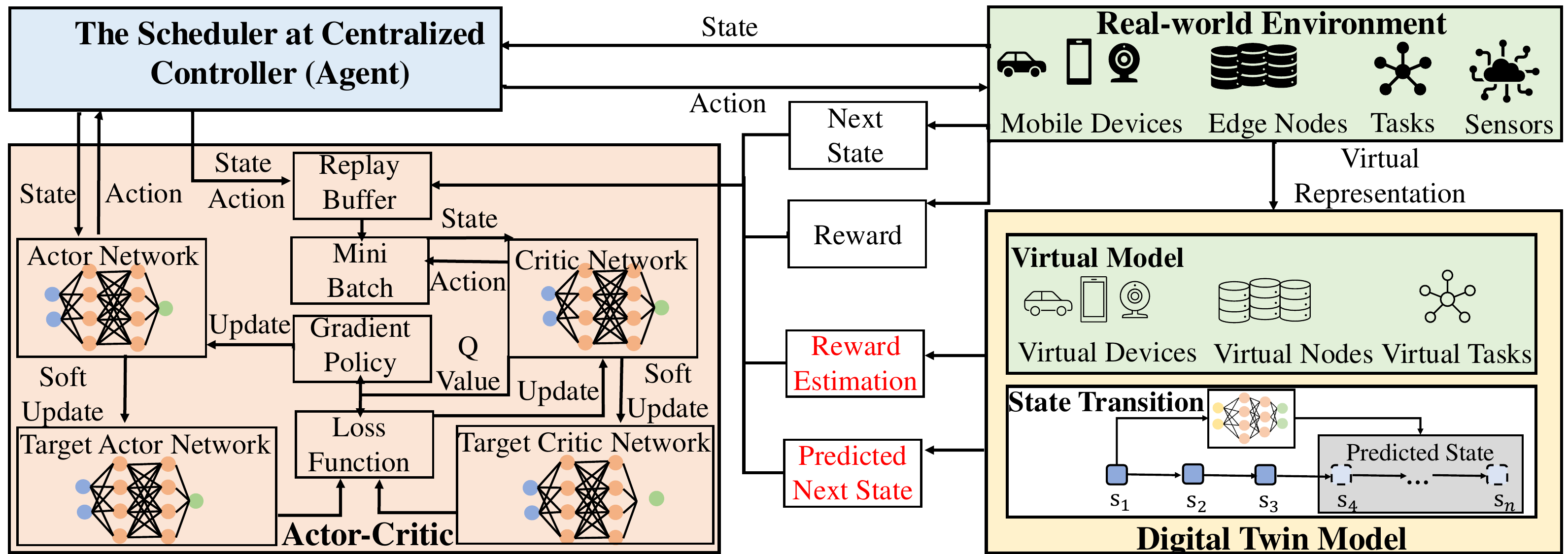}
    \caption{The diagram of digital twin-assisted deep deterministic policy gradient algorithm.}
    \label{fig_ddpg}
\end{figure*}

In Fig.~\ref{fig_ddpg}, we present our digital twin-assisted DDPG framework, composed of four components: the real-world environment, the digital twin model, the actor-critic network, and the centralized scheduler. These components work together to enable efficient mobility-aware task offloading in edge computing environments.

\begin{itemize}
    \item \textbf{Real-world Environment}: Consists of edge nodes, mobile devices, and sensors. Edge nodes and mobile devices continuously generate dynamic state information. Sensors collect real-time data, including task characteristics, network dynamics, and node status.
    
    \item \textbf{Digital Twin Model}: Models and simulates the state transitions of the real-world environment by virtual models. The State Transition function employs mathematical and computational modeling to predict next states and future rewards based on current state-action pairs. This enables the actor-critic network to perform proactive decision-making and explore risk-free potential actions before physical deployment.

    \item \textbf{Actor-critic Network}: The actor network generates deterministic actions based on the current policy, by processing state information from both the real-world environment and digital twin model. It continuously refines its policy through gradient updates informed by the critic's evaluations and digital twin predictions (e.g., next states and future reward). Meanwhile, the critic network evaluates action quality through Q-value computation, utilizing state predictions from the digital twin. It maintains value estimates and provides essential feedback for policy improvement. The integration with digital twin further enhances learning accuracy.

    \item \textbf{Centralized Scheduler}: Coordinates to deploy task offloading decisions made by the actor-critic network in the real-world environment.
\end{itemize}

The actor network adopts a policy-oriented approach, whereas the critic network employs a value-based methodology. The experience pool archives each state transition $(s_t, a_t, r_t, s_{t+1})$. The deterministic policy $\mu$ is formulated as:

\begin{equation}
 \mu: s_t \rightarrow a_t
\end{equation}

This strategy is approximated using a continuous function parameterized by $\theta$:

\begin{equation}
    \mu_\theta (a_t | s_t) = P(a_t | s_t; \theta)
\end{equation}

The primary goal is to learn the optimal policy that maximizes the progressive rewards:

\begin{equation}
    J(\theta)=\mathbb{E}_{s_t \sim \rho^{\mu}, a_t \sim \mu}[r]
\end{equation}

Here, $\rho^{\mu}$ represents the state transition probability given the action distribution $\mu$ and $r$ is the expected reward.

To mitigate the high variance in the policy gradient estimator, the actor-critic network approximates the expected returns instead of the original term through a function $Q_{\omega}(s, a)$. The gradient of the objective $J$ is calculated as:

\begin{equation}
    \begin{aligned}
    \nabla_{\theta} J(\theta)=\mathbb{E}_{s_t \sim \rho^{\mu}}\left[\nabla_{\theta} \mu_{\theta}(a \mid s_t) \nabla_{a} Q^{\prime}(s_t, a)|_{a=\mu_{\theta}(s_t)} \right]
    \end{aligned}
\end{equation}

A replay buffer stores previous system state transition experiences, which are randomly sampled during training to enhance learning performance. 

To update the weights of the critic network, we use a batch of experiences that is randomly sampled from the replay buffer. The training objective is to minimize the difference between $Q(s_t, a_t; w)$ and $Q^{\prime}(s_t, a_t; w^{\prime})$ using the loss function $L$:

\begin{equation}
    L = 1/N \sum_i (y_i - Q(s_t, a_t; w))^2
\end{equation}

\begin{equation}
    y_i = r_i + \gamma Q^{\prime}(s_{i+1}, \mu^{\prime}_{\theta^{\prime}} (s_{i+1}); w^{\prime})
\end{equation}

Where $N$ is the number of samples from the experience pool, and $y_i$ is the temporal difference target for Q-learning. $w$ and $w^{\prime}$ are weights of the critic network.

As described in Algorithm~\ref{alg_ddpg}, MDT-DRL integrates real-time mobility data and uses a digital twin model to enhance the prediction of future states, optimizing decision-making in dynamic environments. The process starts by initializing the actor and critic networks with weights $\theta$ and $w$, respectively (line $1$), and their corresponding target networks, initialized to track these weights (line $2$). A replay buffer $B$ is also set up to store state transitions (line $3$). For each training episode (lines $4-25$), the initial environment state $s_t$ is obtained (line $5$). A random process $N$ for action exploration is initialized (line $6$). During each time step (lines $7-24$), the state $s_t$ is augmented with real-time mobility data $m_t$ to accurately capture current environmental dynamics (line $8$). The digital twin model predicts the reward $r_t$ and the next state $\hat{s}{t+1}$ based on this augmented state using the function $f_{\phi_s}(s_t, a_t, m_t)$ (line $9$). The agent selects an action $a_t$ that maximizes the predicted reward, considering the current state, the digital twin's predicted future state, and the exploration noise (line $10$). This action is then executed in the collaborative edge computing environment, resulting in an observed reward $r_t$ and a new state $s_{t+1}$ (line $11$). These transitions $(s_t, a_t, r_t, s_{t+1})$ are stored in the replay buffer $B$ (line $12$). To update the model, a minibatch of transitions is randomly sampled from the buffer (line $13$). The target for Q-learning is computed (line $14-15$), and the critic network is updated by minimizing the loss (line $16-17$). The actor network is updated using policy gradients derived from the Q-values (line $18-19$). Finally, the target networks are softly updated to follow the learned networks, ensuring stable training (lines $20-23$).

\begin{algorithm}[t]
	\caption{MDT-DRL Algorithm}
	\label{alg_ddpg}
	\textbf{Input:} Training episode length $Y$, training sample length $T$; DAG task number $\beta$, edge node number $\alpha$, edge link number $p$;
	\begin{algorithmic}[1]
	  \State Randomly initialize actor network $A_\theta$ and critic network $c_w$ with weights $\theta$ and $w$, respectively
   
        \State Initialize target networks $A_{\theta'}$ and $c_{w'}$ with weights $\theta' \gets \theta$ and $w' \gets w$
	    \State Initialize replay memory $B$
	    \For {episode $\gets 0$ \textbf{to} $Y$}
                \State Get environment state $s_t$
                \State Initialize a random process $N$ for action exploration
                \For {$t \gets 1$ \textbf{to} $T$}
                \State Augment current state $s_t$ with real-time mobility data $m_t$
                \State Use digital twin to predict reward $r_t$ and next state $\hat{s}_{t+1} \leftarrow f_{\phi_s}(s_t, a_t, m_t)$
                \State Select action $a_t = ( q_t, \eta_t, \epsilon_t )$ with the maximum reward according to the current state, future state, current policy, and exploration noise
                % \EndFor
                \State In collaborative edge computing, execute action $a_t$ and obtain the reward $r_t$ and new state $s_{t+1}$
                \State Store state transition $(s_t, a_t, r_t, s_{t+1})$ in pool $B$
                \State Randomly select a minibatch of $N$ transitions $(s_i, a_i, r_i, s_{i+1})$ from $B$.
                \State Compute the target for Q-learning update:  
                \State $y_i \gets r_i + \gamma Q^{\prime} (s_{i+1}, \mu^{\prime}_{\theta^{\prime}} (s_{i+1}); w^{\prime})$
                \State Update the critic network by minimizing the loss
                \State $L = 1/N \sum_i (y_i-Q(s_i, a_i;w))^2$
                \State Update the actor network $\nabla_{\theta_\mu} J$ as follows: 
                % \State $\nabla_{\theta_\mu} J \approx 
                \State $1/N \sum_i Q(s_t, a_t;w)|_{s_l=s_i,a=\mu_\theta (s_i)}\allowbreak\,\nabla_{\theta_\mu} \mu_\theta (s_t) |_{s_t = s_i}$
                \State $\theta^{\prime}_{\mu^{\prime}} \gets t \theta_\mu + (1-t) \theta^{\prime}_{\mu^{\prime}}$\Comment{Update one of the target}
                \State networks
                \State $w^{\prime}_{Q^{\prime}} \gets t w_Q+(1- t) w^{\prime}_{Q^{\prime}}$\Comment{Update the other}
                \State target network
            \EndFor
        \EndFor
	\end{algorithmic} 
\end{algorithm}

\section{Performance Evaluation}\label{sec:performance-evaluation}

The performance evaluation is divided into two main sections: testbed experiments and simulation experiments. We provide a detailed examination of the metrics, the configurations, and the baseline algorithms.

\textbf{Metric \& Baselines.} We evaluate our algorithms primarily through the Average Completion Time (ACT) and Energy Consumption (EC). The baselines are as follows:

\begin{itemize}

    \item Local Execution (LE): Tasks are run on end devices, negating the need for network flow scheduling.
    
    \item Greedy: This strategy computes the estimated completion time for each task and prefers the device with the minimal time for offloading. Network flow scheduling is the First Come, First Served strategy.

    \item DDPG: It only uses the DDPG in MDT-DRL without the digital twin modeling algorithm.

\end{itemize}

\subsection{Comparison of MDT-DRL and Baselines on Testbed}

\begin{figure*}[t]
    \centering
    \includegraphics[width = 0.6\linewidth]{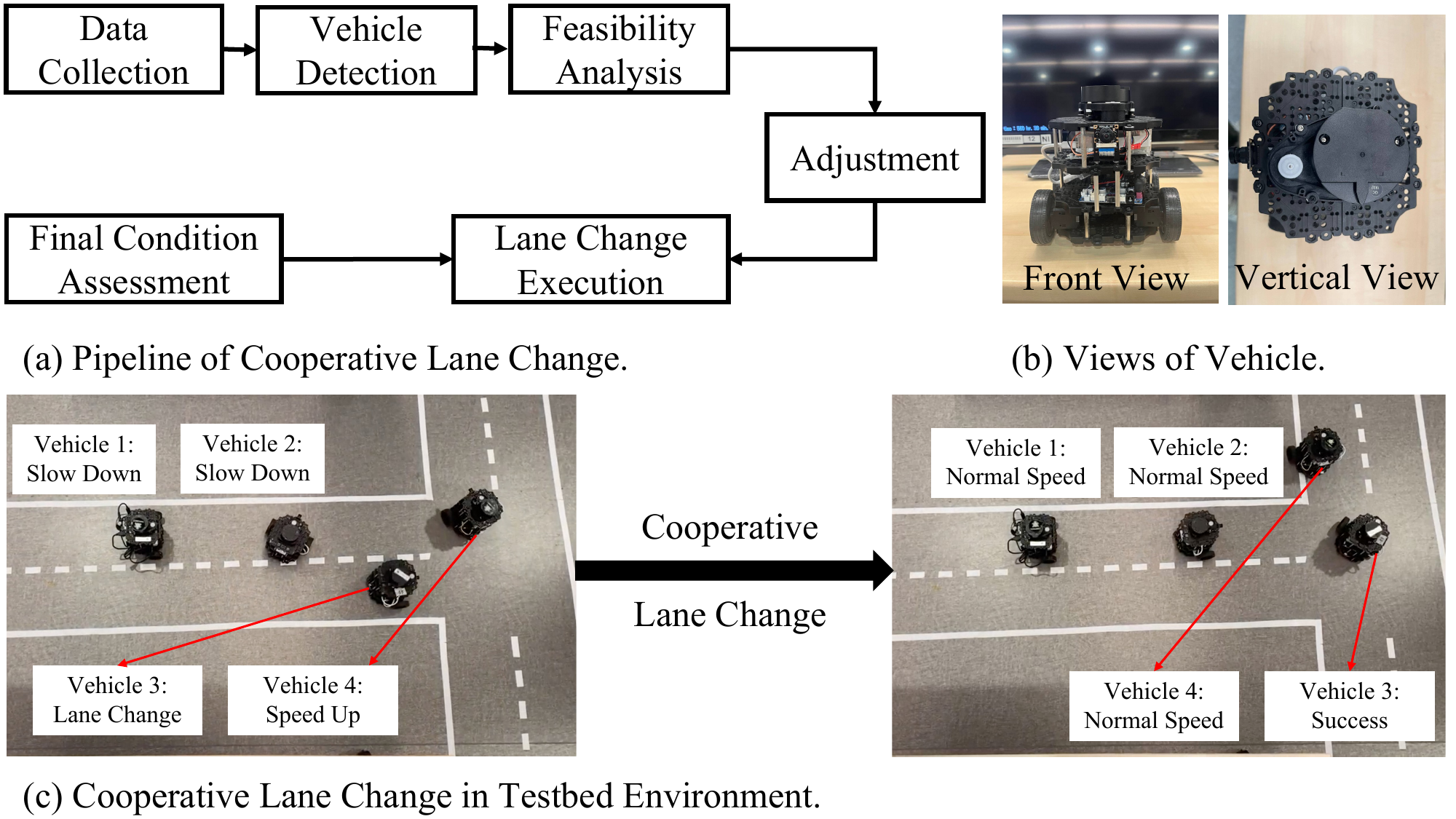}
    \caption{The testbed including Pipeline of Cooperative Lane Change, Vehicle, and Testbed Environment.}
    \label{fig_testbed}
\end{figure*}

The testbed environment includes four IP cameras, four edge devices, a router, a master device, and a roadway setup consisting of four intersecting lanes. As shown in Fig.~\ref{fig_testbed} (b), each edge device comprises a vehicle equipped with an NVIDIA Jetson Xavier NX, featuring a 384-core Volta GPU and 8 GB of RAM, and an IP camera for real-time video analytics. The master device is a high-performance workstation, containing four Intel Core i5-8300H processors and $16$ GB of RAM, serving as the scheduler. Network connectivity among the edge devices and the camera is established through a router. As depicted in Fig.~\ref{fig_testbed} (c), cooperative lane change is designed to evaluate vehicular safety and navigation systems. In the initial phase, Vehicle $1$ and Vehicle $2$ slow down, Vehicle $3$ initiates a lane change, and Vehicle $4$ speeds up to create a safe gap. After the successful lane change, all vehicles return to normal speed.

\textbf{Pipeline of Cooperative Lane Change:} As illustrated in  Fig.~\ref{fig_testbed} (a), cooperative lane change is a critical component designed to enhance vehicular safety and navigation. The process begins with the data collection phase, where sensors gather environmental data, followed by vehicle detection, which involves identifying and classifying surrounding vehicles. Next, the feasibility analysis step evaluates the potential for a safe lane change by analyzing gaps and assessing risks. If necessary, adjustments are made to the vehicle's speed and trajectory. The lane change execution phase then implements the lane change, continuously monitoring the surroundings to ensure safety. Finally, the condition assessment evaluates the vehicle's stability and monitors for any immediate post-change hazards. This pipeline utilizes advanced algorithms and convolutional neural networks (CNNs) for real-time detection and tracking of lane markings from video streams provided by IP cameras. Dynamic lane change assistance integrates real-time traffic data to guide vehicles safely, and the entire system is accessible via RESTful APIs, allowing for seamless integration with other systems and components within the Testbed \cite{gong2021efficient}.

\begin{figure}[t]
    \centering
    \includegraphics[width = 0.6\linewidth]{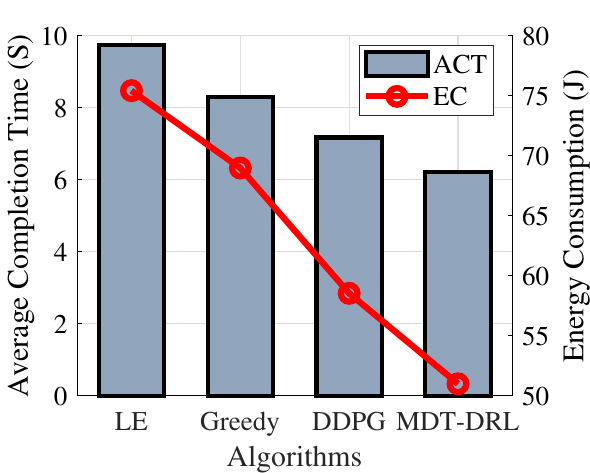}
    \caption{Comparison of MDT-DRL and baselines on testbed.}
    \label{fig_testbedRes}
\end{figure}

\textbf{Experimental Results:} In Fig.~\ref{fig_testbedRes}, in terms of Average Completion Time (ACT), MDT-DRL exhibits superior performance when compared to the baselines. This can be attributed to MDT-DRL's sophisticated decision-making process, which ensures efficient task completion. Specifically, MDT-DRL reduces ACT by $36.3\%$ compared to LE, $25.2\%$ compared to Greedy, and $13.4\%$ compared to DDPG. In terms of Energy Consumption (EC), MDT-DRL significantly outperforms the baselines, showcasing its ability to optimize the balance between computational load and energy usage. MDT-DRL reduces EC by $32.4\%$ compared to LE, $26.1\%$ compared to Greedy, and $12.9\%$ compared to DDPG, further highlighting its efficiency.

\subsection{Simulation Settings}

\textbf{Network Model.} We adopt a stochastic topology model to generate a network topology with $8$ edge nodes \footnote{Random topology generator, 2016. [Online]. Available: \url{https://github.com/cesarghali/topology-generator/}}. Inspired by \cite{sahni2020multi}, we give the following parameters of processing speed and link bandwidth. The processing speed at edge nodes follows a Gaussian distribution, with a mean of $40$ Mcps (megacycles per second) and a $80\%$ standard deviation. Similarly, the processing speed of end devices follows a normal distribution, with a mean of $10$ Mcps and a $20\%$ standard deviation. The bandwidth of edge links between nodes is modeled using a normal distribution with an average value of $10$ Mbps (megabits per second) and an $80\%$ standard deviation. These specific settings reflect the variability typically observed in CEC environments \cite{sahni2020multi}, ensuring that our simulation captures inherent heterogeneity in processing capabilities and network conditions.

\textbf{Mobility Model.} The moving range of edge nodes is limited to $[1500,1500]$ square meters \cite{zhao2023meson}. In mobility management, the random waypoint model \cite{bai2004survey} is a random model for the movement of mobile users, and how their location, velocity, and acceleration change over time. Random waypoint models are used for simulation purposes when our algorithm and baselines are evaluated. 

\textbf{Synthetic Dataset.} DAGs for task simulation are generated using a stochastic DAG generator. Attributes for each DAG task include identifiers for tasks and subtasks, data sizes, computational demands, release times, and originating devices. The structure of these DAG tasks, specifically the number of nodes, follows a Gaussian distribution, ranging from $1$ to $100$ \cite{sahni2020multihop}. Inter-layer dependencies are uniformly distributed. Task attributes like data volume and computational requirements are derived from normal distributions with specified means and deviations. Task initiation times are determined using a Poisson distribution. For the synthetic dataset, we use the first $1000$ tasks from a dataset for training\cite{meng2019dedas}. We evaluate MDT-DRL on another $40$ tasks from a different dataset.

\textbf{Real-world Dataset.} Modifications are applied to real-world data from the Alibaba cluster trace \footnote{Alibaba cluster-trace-v2018, 2018. [Online]. Available: \url{https://github.com/alibaba/clusterdata/tree/master/cluster-trace-v2018}} to construct suitable DAGs, compensating for gaps in the original data. Task computational loads are adjusted based on operational durations, scaled by CPU plans, while task data volumes are drawn from a Gaussian distribution. The task release time is randomly set using a Poisson distribution, with tasks distributed randomly across the network nodes. For the real-world dataset, we use the first $1000$ tasks from a dataset for training \cite{meng2019dedas}. We evaluate MDT-DRL on another $40$ tasks from a different dataset.

\subsection{Covergence Behavior}
\begin{figure*}[t]
    \begin{minipage}[t]{0.32\linewidth}
        \centering
        \includegraphics[width=\linewidth]{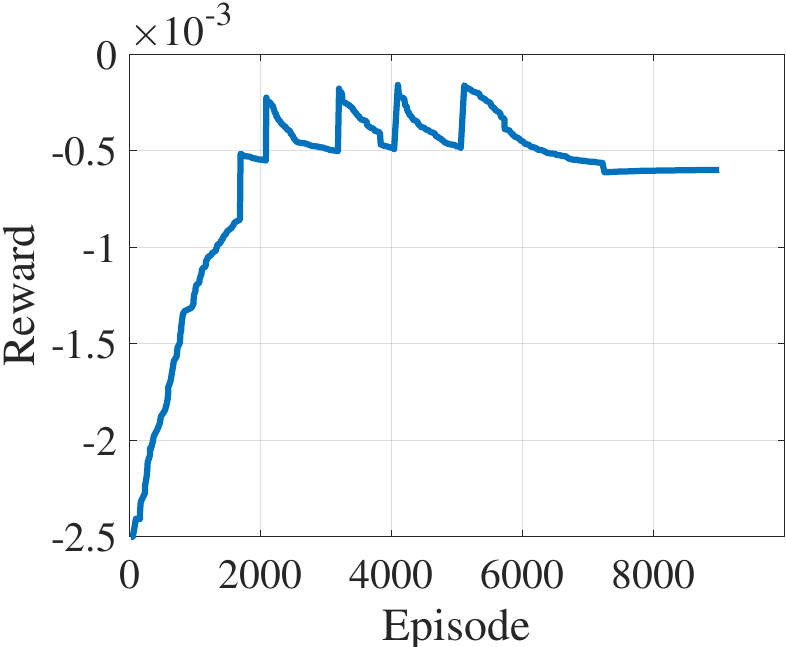}
    \end{minipage}
    \hspace{0.1cm}
    \begin{minipage}[t]{0.32\linewidth}
        \centering
        \includegraphics[width=\linewidth]{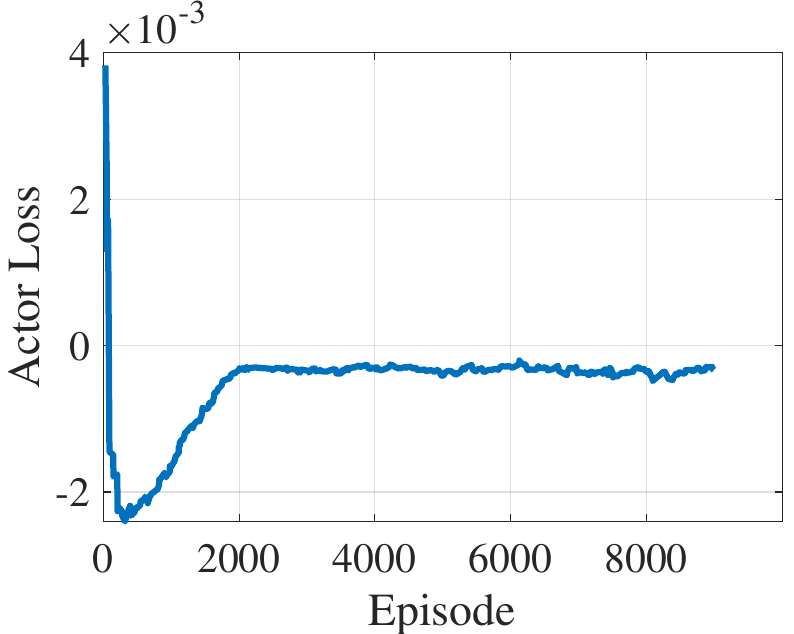}
    \end{minipage}
    \hspace{0.1cm}
    \begin{minipage}[t]{0.32\linewidth}
        \centering
        \includegraphics[width=\linewidth]{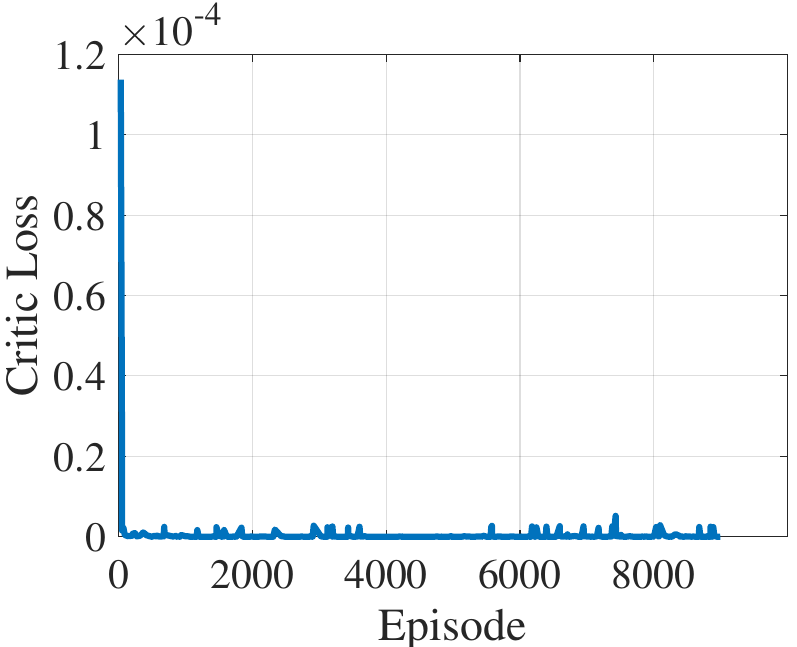}
    \end{minipage}
    \caption{The values of reward, actor loss, and critic loss during the training process of our algorithm.}
    \label{fig:covergence}
\end{figure*}

MDT-DRL is implemented on our platform equipped with $32$ cores and $2$ GPU cards. In Fig.~\ref{fig:covergence}, our experimental results show that the training converges after approximately $8000$ episodes. The training parameters are as follows: the replay memory size is set to $10000$, with a mini-batch size of $64$, indicating the number of memories used for each training step. The learning rates of actor and critic networks are set at $0.001$ and $0.002$, respectively. The reward discount is set at $0.9$, and we use a soft replacement parameter of $0.01$.  We choose two well-trained models of our algorithm to test MDT-DRL and baselines on synthetic and real-world datasets: one for the Latency Optimal (LO) target and the other for the Energy Efficient (EE) target.

\subsection{Time Complexity Analysis}

\begin{figure}[t]
    \centering
    \includegraphics[width=0.6\linewidth]{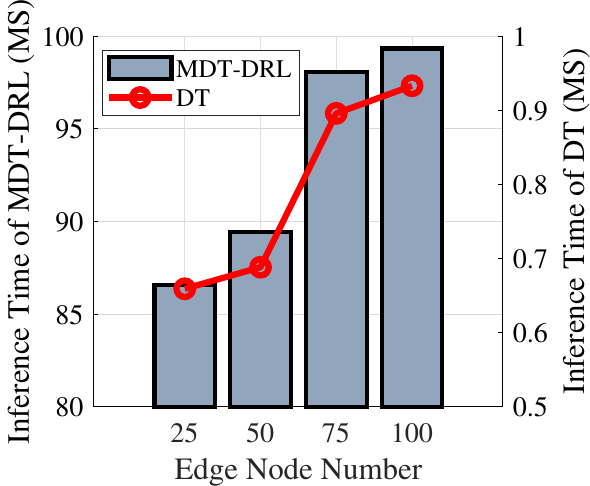}
    \caption{Impact of edge node number on inference time of digital twin modeling and the MDT-DRL.}
    \label{fig:overhead}
\end{figure}

We analyze the time complexity of the digital twin (DT) modeling algorithm and the MDT-DRL algorithm. Specifically, the time complexity of the DT algorithm depends on model parameters and computational requirements, both of which increase with the number of edge nodes. Similarly, the complexity of the MDT-DRL algorithm is influenced by the size of the state-action space, which grows proportionally with the number of edge nodes. To evaluate their performance, we analyze the inference time of both  DT and MDT-DRL algorithms on the real-world dataset as the number of edge nodes increases. As illustrated in Fig.~\ref{fig:overhead}, the inference time of both DT and MDT-DRL algorithms increases as the number of edge nodes increases from $25$ to $100$. Notably, since  DT is an integral component of the MDT-DRL algorithm, MDT-DRL exhibits a longer inference time due to its more complex computational process. However, even with 100 edge nodes, the inference time of MDT-DRL remains under $0.1$ s, which is negligible compared to the time cost of task offloading.

\begin{figure*}[t]
    \centering
    \begin{minipage}[t]{0.32\linewidth}
        \centering
        \includegraphics[width=\linewidth]{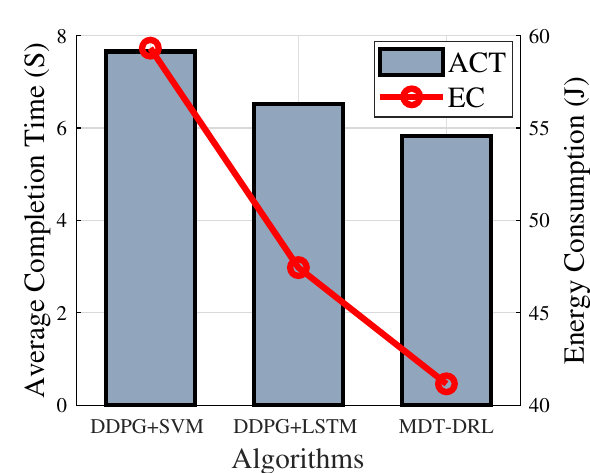}
        \caption{Comparison of MDT-DRL and \\ prediction baselines on ACT and EC.}
        \label{fig:prediction}
    \end{minipage}\hspace{0.5mm}
    \begin{minipage}[t]{0.32\linewidth}
        \centering
        \includegraphics[width=\linewidth]{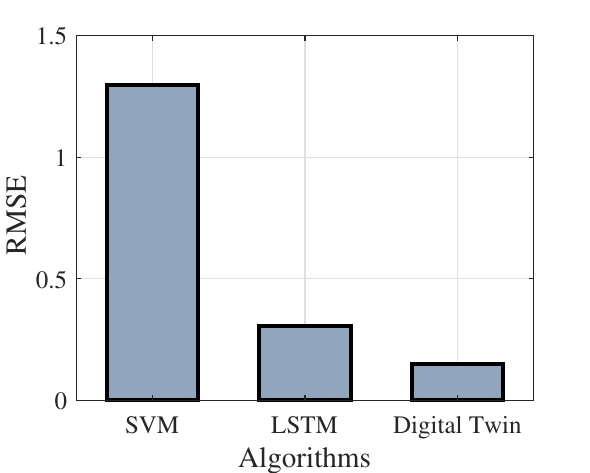}
        \caption{Comparison of MDT-DRL and \\ prediction baselines on RMSE.}
        \label{fig:accuracy}
    \end{minipage}\hspace{0.5mm}
    \begin{minipage}[t]{0.32\linewidth}
        \centering
        \includegraphics[width=\linewidth]{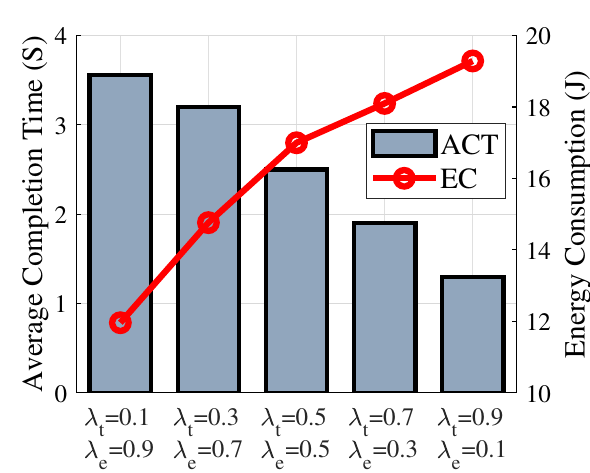}
        \caption{Tradeoff between ACT and EC.}
        \label{fig_tradeoff}
    \end{minipage}%
\end{figure*}

\subsection{Comparison between Digital Twin and Prediction Baselines}
We present a comparative analysis of MDT-DRL and prediction-based baselines on the real-world dataset. The baselines include (1) DDPG + LSTM, which implements the DDPG using a Long Short-Term Memory (LSTM) network for mobility prediction, and (2) DDPG + SVM, which utilizes a Support Vector Machine (SVM) for mobility prediction within the DDPG. We choose the Root Mean Squared Error (RMSE) as the primary metric for evaluating mobility prediction accuracy. RMSE is the square root of the mean of the squared errors. RMSE indicates the accuracy, with lower values representing higher accuracy.

Fig.~\ref{fig:accuracy} illustrates the comparison of RMSE among Digital Twin and baselines. As shown in Fig.~\ref{fig:accuracy}, Digital Twin achieves the lowest RMSE, followed by LSTM and SVM with the highest RMSE. This is because SVM and LSTM are limited to estimating future states based on historical input-output relationships. In contrast, the Digital Twin integrates real-time system updates and interactions,  thereby achieving a lower RMSE and higher prediction accuracy. In Fig.~\ref{fig:prediction}, we compare the performance for MDT-DRL and baselines. Results show that MDT-DRL achieves superior performance on ACT and EC compared to the baselines. This enhanced efficiency can be attributed to the higher prediction accuracy of the Digital Twin, as proved in Fig.\ref{fig:accuracy}. It demonstrates that higher accuracy generally corresponds to improved performance, with reduced ACT and EC. Our MDT-DRL integrates accurate predictions with efficient decision-making, thereby enhancing overall system performance.

\subsection{Tradeoff between Task Completion Time and Energy Consumption}

We explore the balance between task completion time and energy consumption on the real-world dataset, which is fundamental to the system's performance. We use $\lambda_t$ and $\lambda_e$ as the weighting factors for task completion time and energy consumption, respectively, to analyze their tradeoff.

Fig.~\ref{fig_tradeoff} illustrates the performance of the MDT-DRL algorithm on the Alibaba cluster trace dataset under varying conditions of $\lambda_t$ and $\lambda_e$. We investigate four scenarios: 

\begin{itemize}
    \item Scenario 1: $\lambda_t=0.1$ and $\lambda_e=0.9$
    \item Scenario 2: $\lambda_t=0.3$ and $\lambda_e=0.7$
    \item Scenario 3: $\lambda_t=0.5$ and $\lambda_e=0.5$
    \item Scenario 4: $\lambda_t=0.7$ and $\lambda_e=0.3$
    \item Scenario 5: $\lambda_t=0.9$ and $\lambda_e=0.1$
\end{itemize}

In the first two scenarios (Scenario $1$ and $2$), priority is given to energy efficiency by assigning lower values to $\lambda_t$ and higher values to $\lambda_e$. For Scenario $3$, where $\lambda_t=0.5$ and $\lambda_e=0.5$, a balance between task completion time and energy efficiency is sought.  The results from this balanced approach reveal a more moderate performance. Conversely, in the latter two scenarios (Scenario $4$ and $5$), the emphasis shifts towards minimizing task completion time by increasing $\lambda_t$ and decreasing $\lambda_e$.

Overall, results show a significant tradeoff between task completion time and energy consumption. As expected, decreasing task completion time often results in lower energy usage due to more efficient resource utilization. However, this relationship is not strictly linear. Rapid task processing can demand high-intensity energy bursts, suggesting a complex balance is necessary for optimal system performance. Balancing these factors is crucial to achieving both efficient task completion and energy conservation.

\subsection{Performance in the Real-world Dataset}
\begin{figure*}[t]
    \centering
    \setlength{\abovecaptionskip}{0.cm}
    \begin{minipage}[t]{0.254\linewidth}
        \centering
        \includegraphics[width = \linewidth]{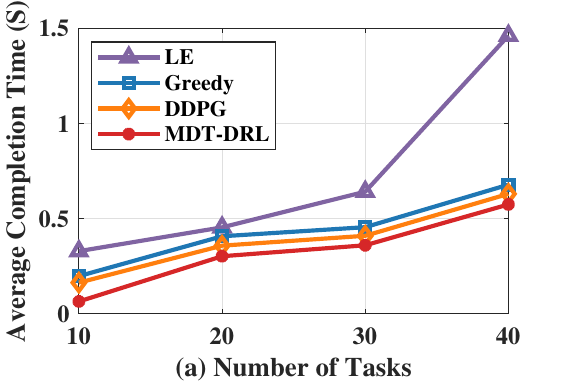}
        \label{fig_task}
    \end{minipage}\hspace{-2mm}
    \begin{minipage}[t]{0.254\linewidth}
        \centering
        \includegraphics[width = \linewidth]{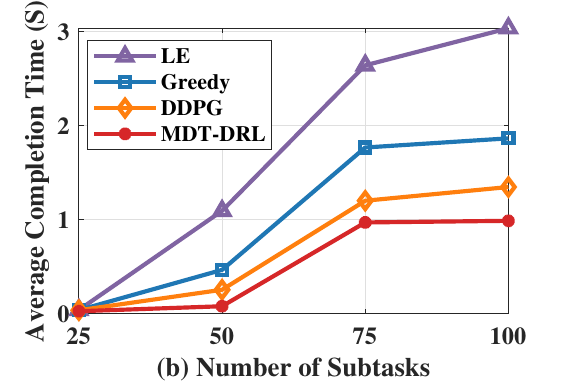}
        \label{fig_subtask}
    \end{minipage}\hspace{-2mm}
    \begin{minipage}[t]{0.254\linewidth}
        \centering
        \includegraphics[width = \linewidth]{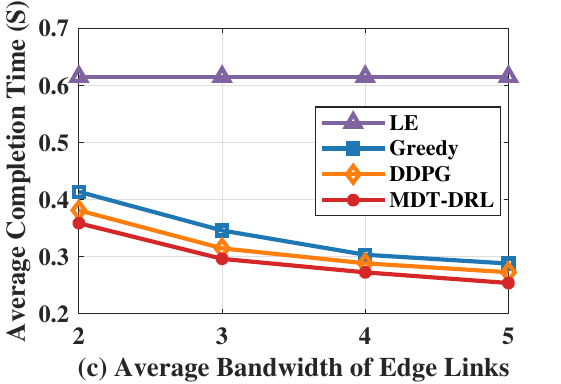}
        \label{fig_bandwidth}
    \end{minipage}\hspace{-2mm}
    \begin{minipage}[t]{0.254\linewidth}
        \centering
        \includegraphics[width = \linewidth]{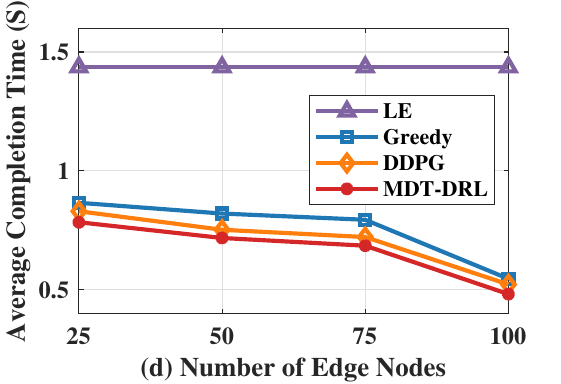}
        \label{fig_node}
    \end{minipage}
    \caption{Simulation Results (ACT) for Real-world Dataset}
    \label{fig_ali}
\end{figure*}

\begin{figure*}[t]
    \centering
    \setlength{\abovecaptionskip}{0.cm}
    \begin{minipage}[t]{0.254\linewidth}
        \centering
        \includegraphics[width = \linewidth]{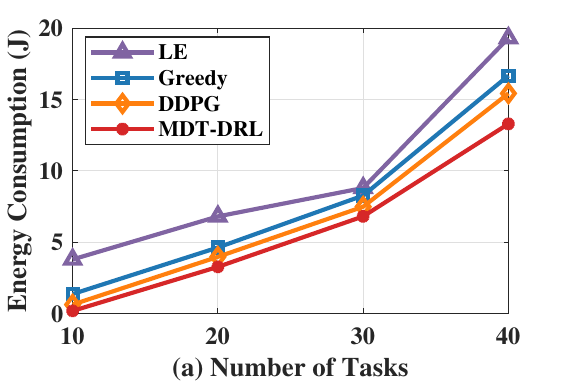}
        \label{fig_taskEC}
    \end{minipage}\hspace{-2mm}
    \begin{minipage}[t]{0.254\linewidth}
        \centering
        \includegraphics[width = \linewidth]{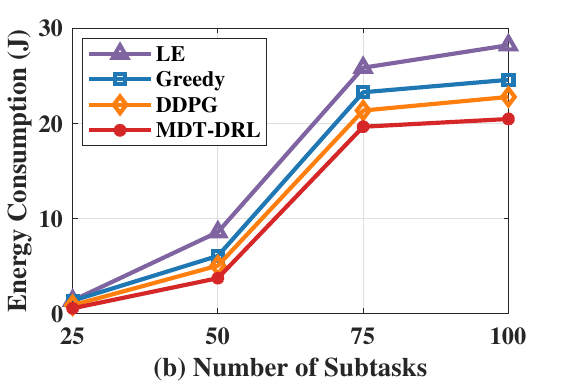}
        \label{fig_subtaskEC}
    \end{minipage}\hspace{-2mm}
    \begin{minipage}[t]{0.254\linewidth}
        \centering
        \includegraphics[width = \linewidth]{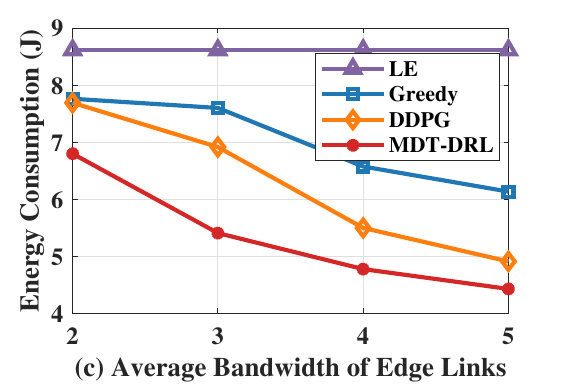}
        \label{fig_bandwidthEC}
    \end{minipage}\hspace{-2mm}
    \begin{minipage}[t]{0.254\linewidth}
        \centering
        \includegraphics[width = \linewidth]{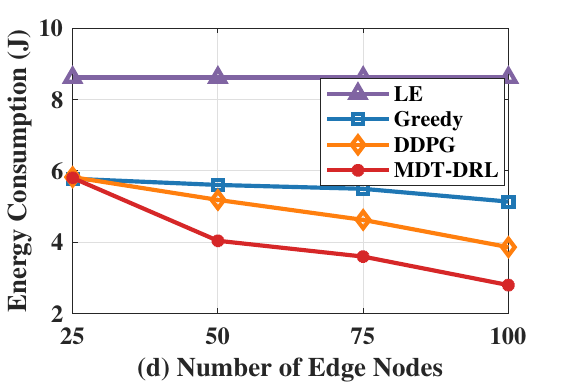}
        \label{fig_nodeEC}
    \end{minipage}
    \caption{Simulation Results (EC) for Real-world Dataset}
    \label{fig_ec}
\end{figure*}

\subsubsection{Effect of Change in the Number of Tasks}

Fig.~\ref{fig_ali}(a) shows the effect of changing the task number from $10$ to $40$ on ACT.  The average ACT difference between LE and MDT-DRL  (LO) is $71.9\%$.  This is because LE executes tasks locally at devices at which they are generated, which leads to a long waiting time for task execution. When the task number increases to $40$, MDT-DRL  (LO) achieves a delay of approximately $5.1\%$ lower than that of DDPG and $8.6\%$ lower than that of Greedy. This is because MDT-DRL  (LO), unlike Greedy and DDPG, incorporates digital twin technology, which can better adapt to the network dynamics and make more efficient offloading decisions.

Fig.~\ref{fig_ec}(a) shows the effect of increasing the number of tasks from $10$ to $40$ on energy consumption. The energy consumption of all algorithms rises with the growing number of tasks. This increase is primarily due to the higher number of network flows and computational loads associated with managing more tasks. Specifically, the average energy consumption gap between LE and MDT-DRL (EE) is $66.3\%$. Remarkably, when the task number reaches $30$, MDT-DRL (EE) exhibits lower energy consumption, $13.9\%$ less than the LE, $7.6\%$ less than the Greedy, and $3.2\%$ less than the DDPG. The limited adaptability of LE results in higher energy consumption compared to Greedy and DDPG. The effectiveness of MDT-DRL (EE) is attributed to its advanced learning-based optimization, which becomes more effective as the task number increases.

\subsubsection{Effect of Change in the Number of Subtasks} 

Fig.~\ref{fig_ali}(b) shows the effect of changing the maximum number of subtasks in a task DAG from $25$ to $100$. LE executes tasks locally at devices at which they are generated, which leads to a larger waiting time as the number of subtasks increases. The average ACT difference between MDT-DRL  (LO) and LE is $81.2\%$. The difference in ACT between MDT-DRL (LO) and DDPG is $26.8\%$ at $100$ maximum subtasks. This is because DDPG lacks the ability to adapt to dynamic changes in the network environment due to the absence of digital twin modeling component. MDT-DRL  (LO) is around $47.1\%$ lower than Greedy in ACT. This is because the Greedy only considers immediate benefits without considering the overall network condition.

Fig.~\ref{fig_ec}(b) illustrates the effect of increasing the subtask number from $25$ to $100$ on EC. All algorithms show a rise in EC as the subtask number grows. This increase is mainly due to the higher computational load and network flows needed to manage more subtasks. The average EC difference between LE and MDT-DRL (EE) is $44.3\%$. MDT-DRL (EE) also shows an average reduction of around $11.4\%$ in energy consumption compared to the DDPG and $19.7\%$ compared to the Greedy. This energy saving is attributed to MDT-DRL (EE)'s ability to optimize task execution and bandwidth allocation. Consequently, MDT-DRL (EE) not only enhances task completion time but also consumes less energy.

\subsubsection{Effect of Change in the Bandwidth of Edge Links}

In Fig.~\ref{fig_ali}(c), the average bandwidth of edge links changes from $2$ Mbps to $5$ Mbps. The ACT of LE is constant due to the absence of network flows. It is expected that MDT-DRL  (LO) performs significantly better than baselines in low bandwidth conditions. When the average bandwidth decreases to $2$ Mbps, MDT-DRL  (LO) achieves an ACT that is around $4.7\%$ lower than that of DDPG and $11.2\%$ lower than that of Greedy, respectively. This is because DDPG, lacking the digital twin technology, cannot adapt to the low bandwidth condition and thus makes inefficient offloading decisions, leading to a higher ACT. On the other hand, Greedy is not able to make full use of computation and bandwidth resources when offloading tasks to target nodes.

In Fig.~\ref{fig_ec}(c), the EC of MDT-DRL decreases as bandwidth increases from $2$ Mbps to $5$ Mbps. This reduction is due to improved efficiency in data transmission at higher bandwidths, which shortens the duration that devices remain in energy-consuming states. The EC for LE remains constant due to the absence of network flows. Moreover, when comparing MDT-DRL (EE) with other algorithms, it is clear that MDT-DRL (EE) is more energy-efficient. At the maximum bandwidth of $5$ Mbps, MDT-DRL (EE)'s EC is around $9.8\%$ less than DDPG, and about $27.8\%$ lower than the Greedy strategy. By effectively managing network resources, MDT-DRL (EE) minimizes energy waste, resulting in lower energy consumption compared to other methods.

\subsubsection{Effect of Change in the Number of Edge Nodes}

In Fig.~\ref{fig_ali}(d), the number of edge nodes changes from $25$ to $100$ on the ACT of tasks. It is expected that an increase in the number of devices decreases the average completion time due to the availability of more resources. However, there is a marginal decrease in completion time after a certain number of devices. MDT-DRL  (LO) performs significantly better than baselines. Greedy is not able to fully use computation and bandwidth resources when offloading tasks to target nodes. There is an average ACT performance difference of $23.7\%$ between MDT-DRL (LO) and Greedy at the number of edge nodes from $25$ to $100$. MDT-DRL (LO) is around $5\%$ lower than DDPG in terms of ACT.

Fig.~\ref{fig_ec}(d) illustrates a trend of decreasing EC for all algorithms except LE as the number of edge nodes increases from $25$ to $100$. This reduction is attributed to a more balanced distribution of tasks across the network, which reduces the workload and active time for individual nodes, consequently lowering energy consumption. However, it's important to consider that excessively increasing the number of edge nodes may not result in proportional gains in energy efficiency and task completion time. Since task and data generation are confined to the first $25$ nodes, the number of edge nodes does not affect the EC of LE. At $100$ nodes, MDT-DRL (EE)'s EC is approximately $27.6\%$ less than DDPG, and about $45.7\%$ lower than Greedy. These differences highlight MDT-DRL (EE)'s effective task allocation and resource management strategies, which optimize task distribution across multiple nodes, efficiently utilizing computation and communication resources.

\subsection{Performance in the Synthetic Dataset}
\begin{figure*}[t]
    \centering
    \setlength{\abovecaptionskip}{0.cm}
    \begin{minipage}{0.254\linewidth}
        \centering
        \includegraphics[width= \linewidth]{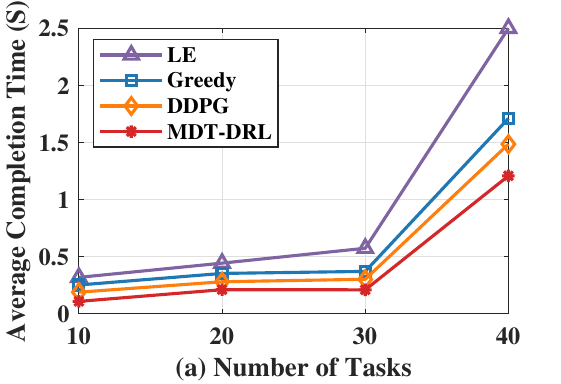}
        \label{fig_rtask}
    \end{minipage}\hspace{-2mm}
    \begin{minipage}{0.254\linewidth}
        \centering
        \includegraphics[width = \linewidth]{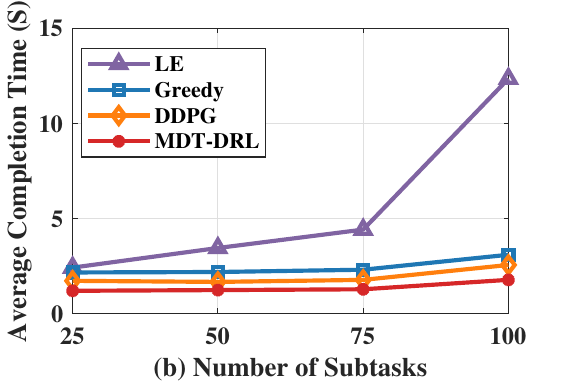}
        \label{fig_rsubtask}
    \end{minipage}\hspace{-2mm}
    \begin{minipage}{0.254\linewidth}
        \centering
        \includegraphics[width = \linewidth]{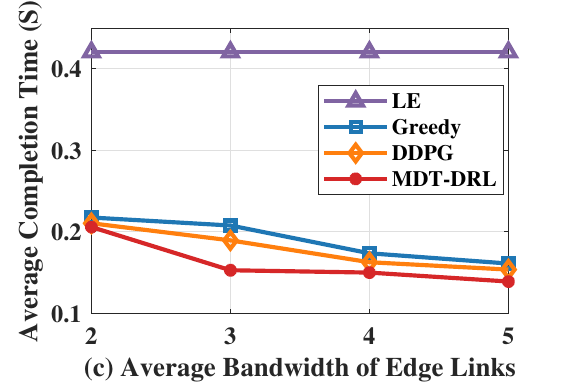}
        \label{fig_rbandwidth}
    \end{minipage}\hspace{-2mm}
    \begin{minipage}{0.254\linewidth}
        \centering
        \includegraphics[width = \linewidth]{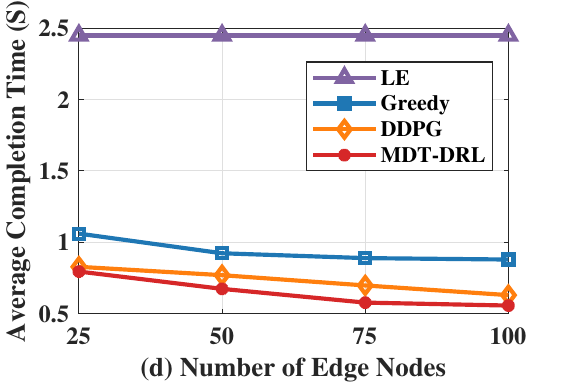}
        \label{fig_rnode}
    \end{minipage}
    \caption{Simulation Results (ACT) for Synthetic Dataset}
    \label{fig_syn}
\end{figure*}

\begin{figure*}[t]
    \centering
    \setlength{\abovecaptionskip}{0.cm}
    \begin{minipage}{0.254\linewidth}
        \centering
        \includegraphics[width= \linewidth]{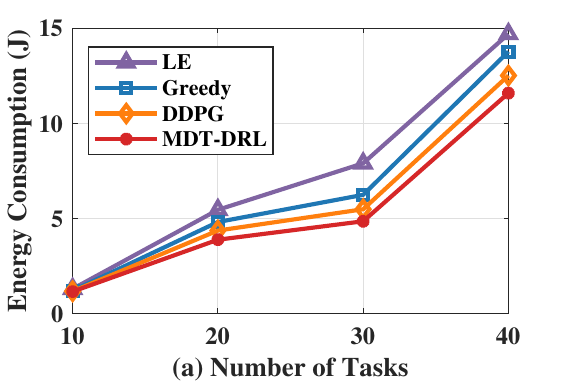}
        \label{fig_rtaskEC}
    \end{minipage}\hspace{-2mm}
    \begin{minipage}{0.254\linewidth}
        \centering
        \includegraphics[width = \linewidth]{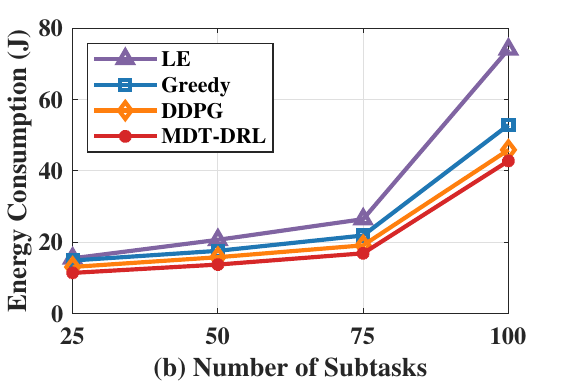}
        \label{fig_rsubtaskEC}
    \end{minipage}\hspace{-2mm}
    \begin{minipage}{0.254\linewidth}
        \centering
        \includegraphics[width = \linewidth]{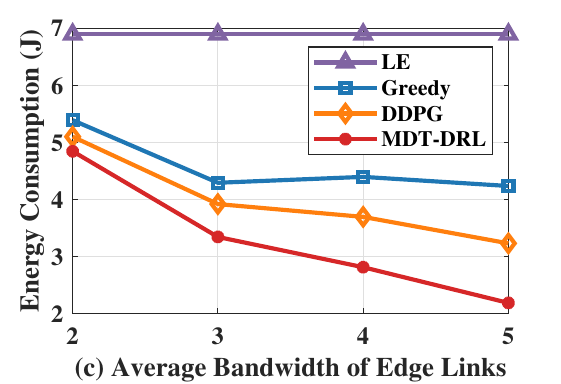}
        \label{fig_rbandwidthEC}
    \end{minipage}\hspace{-2mm}
    \begin{minipage}{0.254\linewidth}
        \centering
        \includegraphics[width = \linewidth]{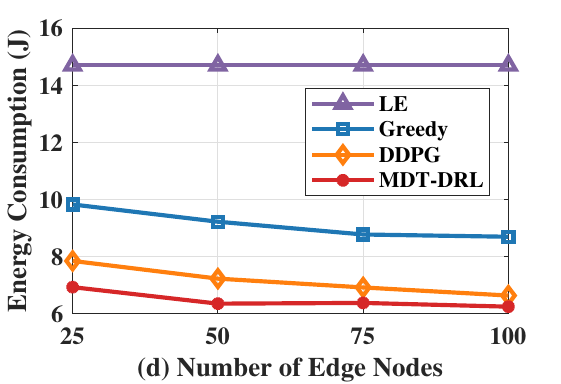}
        \label{fig_rnodeEC}
    \end{minipage}
    \caption{Simulation Results (EC) for Synthetic Dataset}
    \label{fig_synec}
\end{figure*}

\subsubsection{Effect of Change in the Number of Tasks} 

Fig.~\ref{fig_syn}(a) shows an increase in ACT for all algorithms as task number increases from $10$ to $40$. This is due to both increases in the waiting time at devices to execute tasks and the total network flow number. MDT-DRL  (LO) is significantly better than LE. Because LE executes tasks at the local device where the task is generated, resulting in an increase in waiting time for task execution. MDT-DRL  (LO)'s superiority is further evidenced as DDPG is around $21.5\%$ higher than the MDT-DRL  (LO) at $20$ tasks. Because DDPG lacks the ability to adapt to network dynamics, leading to inefficient offloading decisions and consequently higher ACT. Furthermore, MDT-DRL  (LO) averaged about $32.1\%$ lower than Greedy in ACT from $10$ tasks to $40$ tasks. This is because Greedy often leads to suboptimal offloading decisions without considering the overall network condition.

In Fig.~\ref{fig_synec}(a), MDT-DRL demonstrates superior performance in EC compared to the baseline strategies. As the number of tasks increases from $10$ to $40$, MDT-DRL consistently maintains lower EC than the other algorithms, underscoring its efficiency. Specifically, at $40$ tasks, MDT-DRL's EC is about $21.2\%$ lower than LE, around $7.4\%$ less than DDPG, and approximately $26.5\%$ lower than Greedy.

\subsubsection{Effect of Change in the Number of Subtasks}

In Fig.~\ref{fig_syn}(b), the maximum number of subtasks in a task DAG changes from $25$ to $100$ within each task DAG. MDT-DRL  (LO) is significantly better than LE. This is observed because LE does not offload tasks, and the computational load on edge nodes increases with the number of subtasks, resulting in longer waiting times and a higher ACT. MDT-DRL  (LO), on the other hand, achieves around $26.9\%$ lower ACT than Greedy when the number of subtasks increases to $50$. This is because MDT-DRL  (LO), unlike the Greedy strategy, is capable of making more informed offloading decisions by considering the overall network condition rather than just the immediate completion time of each edge node. When the number of subtasks increases to $100$, MDT-DRL  (LO) achieves an average delay of $23.2\%$ lower than DDPG and $31.7\%$ lower than Greedy. Because DDPG and the Greedy strategy, due to their lack of adaptability and short-sighted nature in dynamic environments respectively, are unable to efficiently manage the increased computational load, leading to a higher average delay.

In Fig.~\ref{fig_synec}(b), MDT-DRL (EE) exhibits lower energy consumption compared to baselines as the number of subtasks increases from $25$ to $100$. At $100$ subtasks, MDT-DRL (EE)'s energy consumption is $42.3\%$ less than LE, $15.9\%$ less than Greedy, while also maintaining a smaller difference of $4.7\%$ less energy consumption compared to DDPG.

\subsubsection{Effect of Change in the Bandwidth of Edge Links} 

In Fig.~\ref{fig_syn}(c), the average bandwidth of edge links changes from $2$ Mbps to $5$ Mbps. The ACT of LE is constant due to all tasks running on local edge nodes where tasks are generated, and network flow scheduling is ignored. When the average bandwidth increases to $5$ Mbps, MDT-DRL  (LO) achieves a delay of $66.9\%$ lower than LE. This is because MDT-DRL  (LO), unlike LE, leverages the increased bandwidth to offload tasks more efficiently. The ACT of Greedy and DDPG is significantly higher than LE at a low bandwidth of $2$ Mbps. This is because both Greedy and DDPG rely on network bandwidth for offloading tasks, and their performance deteriorates when the bandwidth is limited. There is a decrease in ACT performance difference between MDT-DRL (LO) and DDPG from about $19.3\%$ at the average bandwidth of $3$ Mbps to $9.5\%$ at the average bandwidth of $5$ Mbps. This is because DDPG, despite its limitations, can still benefit from the increased bandwidth. MDT-DRL  (LO) is around $5.4\%$ lower than Greedy in terms of ACT at the average bandwidth of $2$ Mbps and $20.0\%$ less at the average bandwidth of $5$ Mbps. Because MDT-DRL (LO), with its adaptive ability, makes more efficient use of the available bandwidth compared to Greedy.

Fig.~\ref{fig_synec}(c) illustrates the impact of varying the average bandwidth in edge links from $2$ Mbps to $8$ Mbps on the EC of tasks. The EC for LE remains constant since all tasks are executed on edge nodes where they are generated. At the bandwidth of $5$ Mbps, MDT-DRL (EE) is $68.3\%$ lower than LE, about $48.4\%$ lower than Greedy, and around $32.4\%$ less than DDPG. It demonstrates the adaptability of MDT-DRL (EE) to dynamic network conditions.

\subsubsection{Effect of Change in the Number of Edge Nodes} 

In Fig.~\ref{fig_syn}(d), there is a decrease in ACT for all algorithms due to an increase in the number of devices. MDT-DRL  (LO) is significantly better than LE. DDPG obtains around $12.4\%$ higher ACT than MDT-DRL (LO). MDT-DRL (LO) is around $26.0\%$ lower than Greedy on ACT. MDT-DRL (LO) effectively leverages the increased number of edge nodes to distribute tasks more evenly, thereby reducing ACT.

Fig.~\ref{fig_synec}(d) illustrates the effect of increasing edge node number from $25$ to $100$ on the EC of tasks in the synthetic dataset. Since task and data generation are confined to the first $25$ nodes, the EC for LE remains constant. At $100$ nodes, MDT-DRL (EE) demonstrates exceptional energy efficiency compared to the baselines. It consumes approximately $57.6\%$ less energy than LE, around $5.9\%$ less energy than DDPG, and nearly $28.2\%$ less energy than Greedy. 

\section{Conclusion}\label{sec:conclusion}

In this paper, we formulate a novel optimization problem of joint mobility-aware dependent task offloading and bandwidth allocation. The objective is to optimize QoS by reducing task completion time and energy consumption. To tackle the challenges of user mobility and dynamic resource availability, we introduce MDT-DRL, a novel mobility-aware digital twin-assisted deep reinforcement learning algorithm. Experimental results demonstrate that MDT-DRL significantly outperforms state-of-the-art baselines on both real-world and synthetic datasets. Our future work will focus on extending MDT-DRL in a distributed manner to improve efficiency in large-scale edge computing systems. 

\section*{Acknowledgment}
This work was supported in part by the Research Institute for Artificial Intelligence of Things, in part by Hong Kong Polytechnic University, in part by Hong Kong (HK) Research Grant Council (RGC) Theme-based Research Scheme (TRS) under Grant PolyU T43-513/23-N, and in part by the National Natural Science Foundation of China (NSFC)/HK RGC Collaborative Research Scheme (CRS) under Grant CRS\_PolyU501/23.

% Use compact biography spacing to fit the 16-page journal pagination.
\makeatletter
\def\@IEEEBIOskipN{1.25\baselineskip}
\makeatother

\begin{IEEEbiography}[{\includegraphics[width=1in,height=1.25in,clip,keepaspectratio]{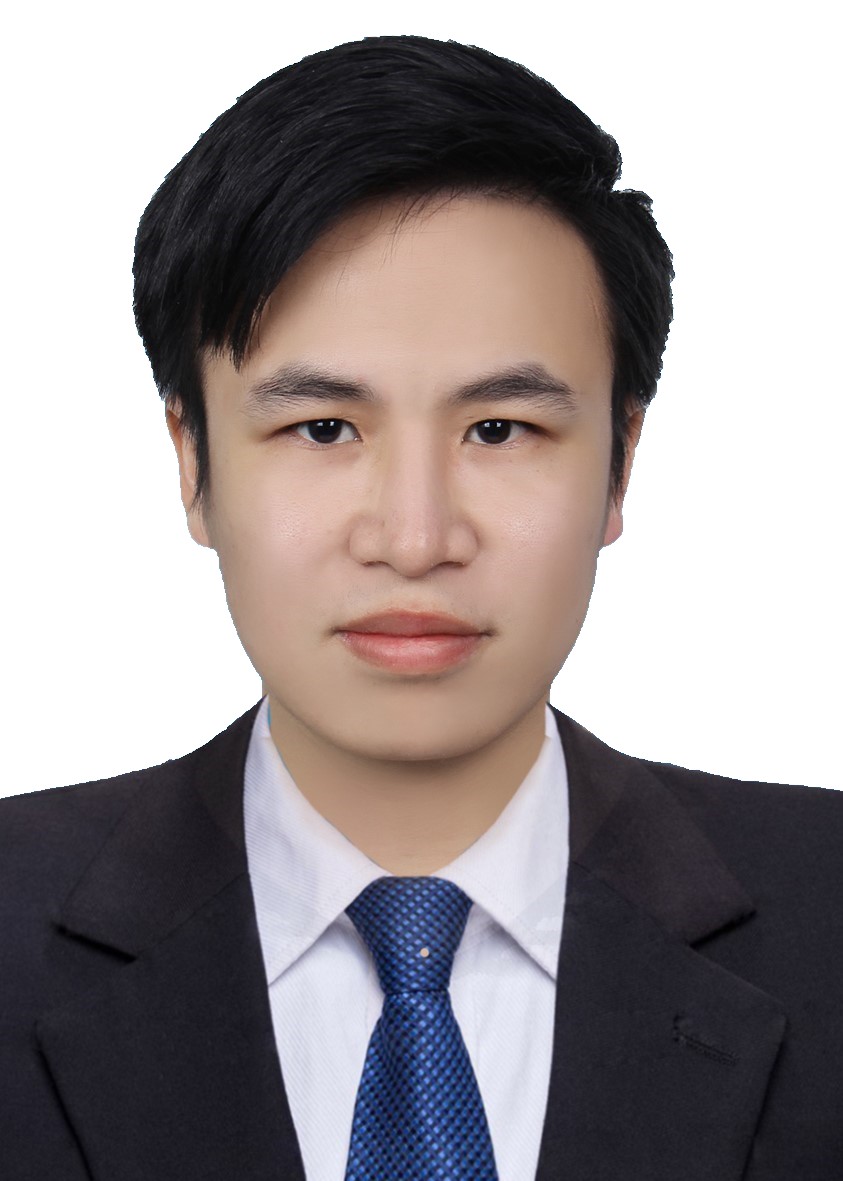}}]{Xiangchun Chen} received the BEng degree in computer science and technology from the Harbin Institute of Technology, China, in 2021. He is currently working toward the PhD degree with the Department of Computing, The Hong Kong Polytechnic University, Hong Kong SAR, China. His research interests lie in edge computing, edge AI, reinforcement learning, and Internet of Things.
\end{IEEEbiography}

\begin{IEEEbiography}[{\includegraphics[width=1in,height=1.25in,clip,keepaspectratio]{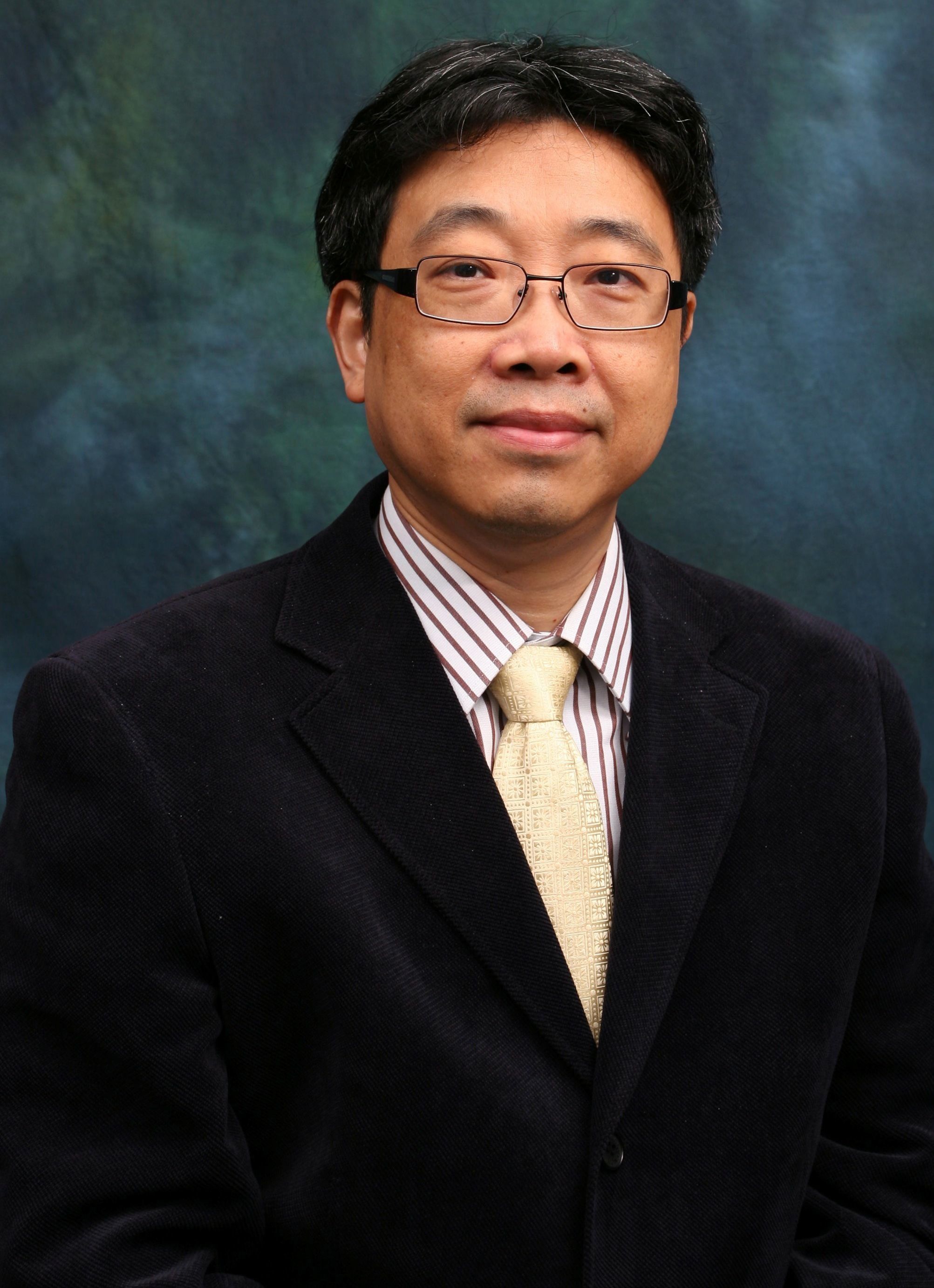}}]{Jiannong Cao (\IEEEmembership{Fellow, IEEE})} is currently the Otto Poon Charitable Foundation professor in data science and the chair professor of distributed and mobile computing with the Department of Computing, The Hong Kong Polytechnic University (PolyU), Hong Kong. He is also the dean of Graduate School and the director of the Research Institute for Artificial Intelligence of Things in PolyU. He is a member of Academia Europaea, a fellow of the China Computer Federation (CCF), and an ACM distinguished member. His research interests include distributed systems and blockchain, wireless sensing and networking, Big Data and machine learning, and mobile cloud and edge computing.
\end{IEEEbiography}

\begin{IEEEbiography}[{\includegraphics[width=1in,height=1.25in,clip,keepaspectratio]{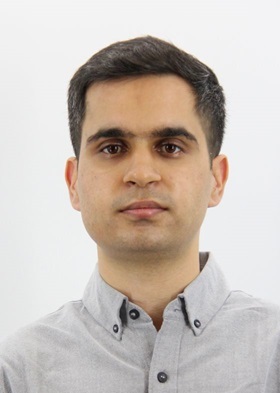}}]{Yuvraj Sahni (\IEEEmembership{Member, IEEE})} received the BE (Hons) degree in electrical and electronics engineering from the Birla Institute of Technology and Science, Pilani, India, in 2015, and the PhD degree from the Department of Computing, The Hong Kong Polytechnic University, Hong Kong, in 2021. He is currently a research assistant professor with the Department of Building Environment and Energy Engineering, The Hong Kong Polytechnic University, Hong Kong. His research interests include wireless sensor networks, edge computing, Internet of Things. and smart buildings.
\end{IEEEbiography}

\begin{IEEEbiography}[{\includegraphics[width=1in,height=1.25in,clip,keepaspectratio]{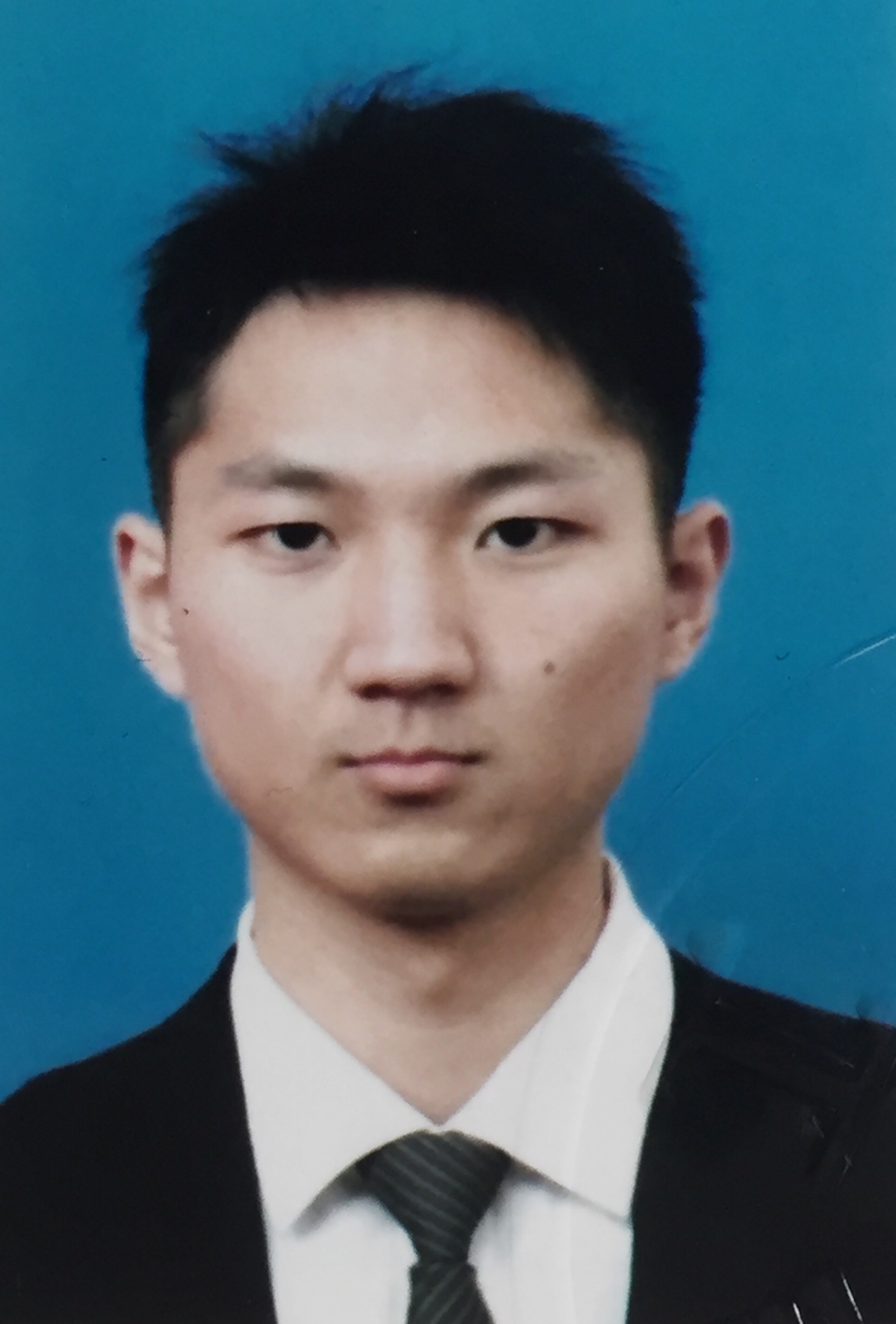}}]{Mingjin Zhang} received the BEng degree in communication engineering from the Wuhan University of Technology, China, in 2019, and the PhD degree from The Hong Kong Polytechnic University, in 2024. He is currently a postdoctoral fellow with the Department of Computing, The Hong Kong Polytechnic University, Hong Kong SAR, China. His research interests include edge computing, edge AI, IoT, and distributed machine learning.
\end{IEEEbiography}

\begin{IEEEbiography}[{\includegraphics[width=1in,height=1.25in,clip,keepaspectratio]{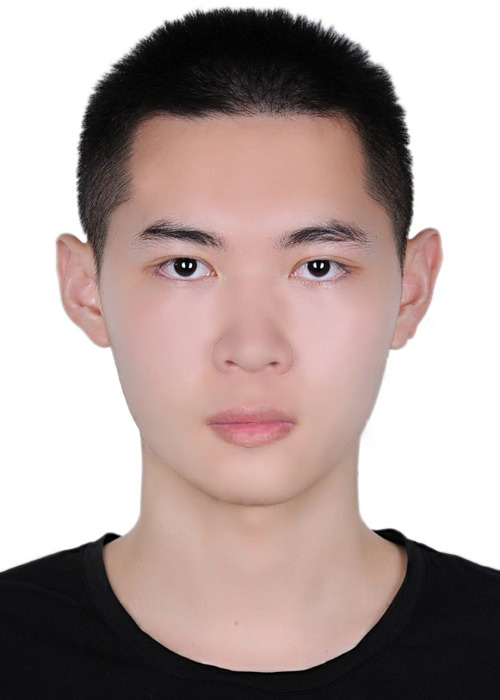}}]{Zhixuan Liang (\IEEEmembership{Member, IEEE})} received the bachelor's degree from Shenzhen University and the master's degree from Hong Kong Polytechnic University. He is a postdoctoral fellow with the Department of Computing, the Hong Kong Polytechnic University. His research interests are machine learning, multiagent reinforcement learning.
\end{IEEEbiography}

\begin{IEEEbiography}
[{\includegraphics[width=1in,height=1.25in,clip,keepaspectratio]{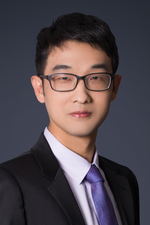}}]{Lei Yang (\IEEEmembership{Member, IEEE})} received the BSc degree from Wuhan University, in 2007, the MSc degree from the Institute of Computing Technology, Chinese Academy of Sciences, in 2010, and the PhD degree from the Department of Computing, Hong Kong Polytechnic University, in 2014. He is currently a professor with the School of Software Engineering, South China University of Technology, China. His research interests include cloud and edge computing, networking and distributed computing, and Internet of Things.
\end{IEEEbiography}

\end{document}